%% file: LRGM.tex
\documentclass[11pt,a4paper]{article}

\usepackage{jheppub}
\usepackage[T1]{fontenc}
\usepackage{lmodern}
\usepackage{booktabs}
\usepackage{placeins}

\makeatletter
\gdef\@fpheader{}
\makeatother
\renewcommand{\afterTocRuleSpace}{\clearpage}
\hypersetup{hypertexnames=false}

\newcommand{\SU}{\mathrm{SU}}
\newcommand{\SO}{\mathrm{SO}}
\newcommand{\Tr}{\mathrm{Tr}}
\newcommand{\diag}{\mathrm{diag}}
\newcommand{\vev}[1]{\langle #1\rangle}
\newcommand{\tPhi}{\widetilde{\Phi}}
\newcommand{\GeV}{\mathrm{GeV}}
\newcommand{\TeV}{\mathrm{TeV}}

\makeatletter
\newcommand{\lrgmAppendixContents}{%
  \let\lrgm@toc@section\l@section
  \renewcommand{\l@section}[2]{%
    \begingroup
    \renewcommand{\numberline}[1]{\makebox[6em][l]{Appendix~####1}}%
    \lrgm@toc@section{##1}{##2}%
    \endgroup}}
\makeatother

\title{\Large The Georgi--Machacek model in a left-right gauge theory}

\author[a]{Xiaokang Du,}
\author[b]{Zhuang Li,}
\author[c]{Yusi Pan,}
\author[d,1]{Fei Wang\note[1]{Corresponding author.}}

\affiliation[a]{Institute of Physics, Henan Academy of Sciences, Zhengzhou 450046, P. R. China}
\affiliation[b]{Information Engineering University, Zhengzhou 450001, P. R. China}
\affiliation[c]{School of Physics and Electronic Engineering, Shangqiu Normal University, Shangqiu 476000, P. R. China}
\affiliation[d]{School of Physics, Zhengzhou University, Zhengzhou 450000, P. R. China}

\emailAdd{xkdu@hnas.ac.cn}
\emailAdd{lizhuangxlx@foxmail.com}
\emailAdd{panyusi0406@foxmail.com}
\emailAdd{feiwang@zzu.edu.cn}

\abstract{We propose to discuss a realization of the Georgi--Machacek type extension of the left-right symmetric model, in which the aligned vacuum expectation values of a real $\SU(2)_L\times\SU(2)_R$ bitriplet can reach tens of GeV without spoiling $\rho\approx 1$ at tree level. In the presence of the bitriplet and a light self-dual bidoublet, a tree-level custodial-preserving part of the left-right symmetric scalar potential can be constructed, which can give an aligned local minimum for both of them. We calculate the one-loop threshold correction from heavy gauge bosons to the difference between the triplet mass-squared parameters. The bitriplet current allows $W_R^\pm$ to decay into $H_5^{\pm\pm}H_5^\mp$. In the $W^\pm W^\pm W^\mp Z$ final state, the same-sign $WW$ and $WZ$ invariant masses peak near the quintuplet mass. For the benchmark inputs, the cross section for this cascade summed over both $W_R$ charges is $31.9~\mathrm{fb}$ at a $100~\TeV$ proton collider. Mu3e Phase~I and nEXO can test the lepton benchmark through $\mu\to3e$ and $^{136}\mathrm{Xe}$ neutrinoless double beta decay, respectively.}

\begin{document}
\maketitle

\section{Introduction}

The discovery of a $125~\GeV$ Higgs boson at the Large Hadron Collider \cite{ATLASDiscovery,CMSDiscovery} opened the way to test scalar contributions to electroweak symmetry breaking beyond the Standard Model (SM). The Georgi--Machacek (GM) model \cite{GeorgiMachacek,ChanowitzGolden} supplements the SM Higgs doublet with a complex $Y=1$ triplet and a real $Y=0$ triplet. The doublet forms a bidoublet and the two triplets form a bitriplet under the global $\SU(2)_L\times\SU(2)_R$ symmetry of the scalar potential \cite{GunionVegaWudka,GunionVegaWudkaNatural,HaberLogan,KunduCustodial}. When the neutral vacuum expectation values (VEVs) of the two triplets are equal, the vacuum preserves the diagonal custodial group and the physical scalars form a quintuplet, a triplet and two singlets. At tree level the quintuplet is fermiophobic, while a singlet can couple more strongly to weak gauge bosons than the SM Higgs boson \cite{LoganRoy,FalkowskiRychkovUrbano}.

Theoretical studies of the GM model and its extensions have examined unitarity, vacuum stability and decoupling \cite{AokiKanemura,ChiangYagyu,HartlingDecoupling,AzevedoVacuum,BairiAhriche,DuPositiveDefinite,GMCPV2023,GMScaleInvariant2025,ChowdhuryNLO,GMBFBrain2023}, as well as electroweak phase transitions \cite{ChiangEWPT,ZhouEWPT,ChenEWPT,GMPhase2026,GMDarkPhase2025} and light scalars \cite{AhricheLight95,ChangDuZhu95,GM95Chen2024,GM95PDC2025,GMExtendedLight2025,GMeGMExcess2026}. Related work includes singlet and supersymmetric extensions and applications to dark matter and neutrino physics \cite{GMSinglet2024,SGMGlobal2025,SGMDark2025,GMLeptogenesis2025}. Higgs measurements and direct searches constrain the GM scalar masses and couplings \cite{HartlingIndirect,LoganRentala,HartlingGMCALC,GodfreyMoats,KillickKumarLogan,ChiangCottinEberhardt,IsmailLoganWu,GhoshTripletVev,ChakrabortiVBF,LuLongLived,ChiangVBS}. Collider studies cover scalar production and decay \cite{GMGenericLHC2025,GMChargedDY2025,GMTopWZ2026,GMFermionDecay2025,GMLightCharged2025,GMChargedW2024,GMDiphoton2025,GMForward2026,GMSameSign2025,EnglertTriplets,GhoshGM} and multiboson and resonance signatures \cite{GMMultiBoson2023,GMTripleHiggs2024,GMX6502024,GMScalarResonances2024}, with further precision tests discussed in Ref.~\cite{GMMuonCollider2023}.

The GM scalar potential has a global $\SU(2)_R$ symmetry, which is explicitly broken in the full theory by hypercharge and Yukawa interactions. Hypercharge, in particular, generates custodial-breaking scalar operators at one loop \cite{BlasiYagyu,KeeshanLoganPilkington,ChowdhuryGMOneLoop}. The supersymmetric custodial triplet model provides one realization of the GM scalar sector at low energies \cite{CortGarciaQuiros,VegaSGM}.

To understand the origin of the global $\SU(2)_L\times\SU(2)_R$ symmetry of the scalar potential, we propose to promote the global $\SU(2)_R$ symmetry to a gauge symmetry in the framework of the left-right (LR) symmetric model. The LR model is an extension of the SM with an enlarged gauge group $\SU(3)_c \times \SU(2)_L \times \SU(2)_R \times \mathrm{U}(1)_{B-L}$ \cite{Pati:1974yy,Mohapatra:1974hk,Mohapatra:1974gc,Senjanovic:1975rk,Senjanovic:1978ev}. The left- and right-handed sectors can be related by parity or charge conjugation. In the parity-symmetric case, the fundamental weak interaction is assumed to be invariant under parity, and the observed parity violation results from the spontaneous breaking of this symmetry. The left-right symmetric model naturally accommodates the right-handed neutrinos, with tiny neutrino masses being generated by the mixed type-I and type-II seesaw mechanisms~\cite{Minkowski:1977sc,Mohapatra:1979ia,Lazarides:1980nt,SenjanovicReview,HatiReview,SenjanovicTelloParity}. For the scalar spectra and vacua, see Refs.~\cite{DeshpandeLRSM,DukaGluzaZralek,MaiezzaHiggs,DevLRVacuum,ChauhanLRVacuum,cao:DAMPE}.  The left-right gauge group can naturally arise in the $\SO(10)$ symmetry-breaking chain $\SO(10)\rightarrow \SU(4)_c\times \SU(2)_L\times \SU(2)_R\rightarrow \SU(3)_c \times \SU(2)_L \times \SU(2)_R \times \mathrm{U}(1)_{B-L}$~\cite{Pati:1974yy,FritzschMinkowski,BertoliniSO10} or through the breaking of other unification groups, such as $\SU(4)_c \times \SU(4)_W$ and $\SU(7)$~\cite{Li:2009sw,Balazs:2009kj,Balazs:2010yw}. Same-sign dileptons probe the Majorana sector at colliders \cite{KeungSenjanovic,MaiezzaLRLHC,NemevsekLHCLimits}. Neutral meson mixing constrains the bidoublet masses and right-handed quark mixing \cite{BeallSoni,BertoliniFlavor,SenjanovicTello,DekensLR}. Charged-lepton flavor violation and neutrinoless double beta decay probe the lepton sector \cite{TelloLR0nu,BarryRodejohann,BonillaLFV}. Direct searches also constrain charged scalars in left-right models \cite{DevLRHiggs}.

Scalar bitriplets with quantum numbers $(1,3,3,0)$ have been used to break parity in supersymmetric left-right models and to mediate dark-matter decays \cite{PatraSUSYBitriplet,BorahXrayBitriplet,BorahIceCubeBitriplet}. We instead focus on the scenario in which the aligned triplet VEVs of the bitriplet can reach tens of GeV while preserving custodial symmetry at tree level. This opens a region in which the bitriplet contributes appreciably to electroweak symmetry breaking. We keep the bitriplet and a self-dual bidoublet light, so that with the scalar boundary conditions in Sec.~\ref{sec:lrgm-potential}, tree-level matching gives the custodial potential of the low-energy GM effective field theory (EFT). We exhibit an aligned local minimum of the full LR tree-level potential and calculate the one-loop heavy gauge contribution to the difference between the triplet mass-squared parameters. The same bitriplet carries a right-handed gauge current that relates the couplings to different $H_5$ pairs. We examine the low-energy GM spectrum and use a scalar benchmark to quantify the four-boson $W_R$ signal. Rare lepton decay rates are evaluated separately at a benchmark with both seesaw contributions \cite{DuGMNeutrino}.

This work is organized as follows. Secs.~2 and 3 present the LR fields and scalar matching. Secs.~4 and 5 discuss the low-energy GM spectrum, the right-handed resonance and rare lepton processes. We conclude in Sec.~6.

\section{The left-right gauge framework}

\subsection{Gauge symmetry and scalar multiplets}\label{sec:lr-scalar-multiplets}

We use $G_{\rm LR}=\SU(3)_c\times\SU(2)_L\times\SU(2)_R\times \mathrm{U}(1)_{B-L}$, where $B$ and $L$ denote baryon and lepton number. The standard fermion assignments are
\begin{equation}
Q_L\sim(3,2,1,1/3),\enspace Q_R\sim(3,1,2,1/3),\quad
 L_L\sim(1,2,1,-1),\enspace L_R\sim(1,1,2,-1).
 \label{eq:lr-fermion-assignments}
\end{equation}
The first three entries label the representations of $\SU(3)_c$, $\SU(2)_L$ and $\SU(2)_R$, and the last gives the $B-L$ charge. The lepton doublet $L_R$ contains the right-handed neutrino $N_R$.

The scalar representations are
\begin{equation}
 \Phi\sim(1,2,2,0),\quad \Sigma\sim(1,3,3,0),\quad
 \Delta_L\sim(1,3,1,2),\quad \Delta_R\sim(1,1,3,2).
\label{eq:scalar-representations}
\end{equation}
\begin{samepage}
The bitriplet $\Sigma$ is real, while the $B-L=2$ triplets are complex. Superscripts denote electric charge in units of the positron charge. For $\Delta_R$ we use
\begin{equation}
\Delta_R=
\begin{pmatrix}
\Delta_R^+/\sqrt2&\Delta_R^{++}\\
\Delta_R^0&-\Delta_R^+/\sqrt2
\end{pmatrix}.
\label{eq:deltaR-components}
\end{equation}
The analogous expression for $\Delta_L$ follows by replacing $R$ with $L$.
\par
\end{samepage}

The VEV $\langle\Delta_R^0\rangle=v_R/\sqrt2$ breaks $\SU(2)_R\times \mathrm{U}(1)_{B-L}$ to hypercharge, with
\begin{equation}
Y=T_R^3+\frac{B-L}{2},\qquad
  g_Y=\frac{g_Rg_{BL}}{\sqrt{g_R^2+g_{BL}^2}}.
  \label{eq:gY}
\end{equation}
Here $g_Y$ is the hypercharge coupling and $T_{L,R}^3$ are the third generators of weak isospin. We match to the electroweak theory at $M_R\sim v_R$ and write $\langle\Delta_L^0\rangle=v_L/\sqrt2$ for the $\Delta_L$ VEV. In the covariant derivatives we use $a,b,c=1,2,3$ for the $\SU(2)_L$ adjoint and $A,B,C,D=1,2,3$ for the $\SU(2)_R$ adjoint, with fundamental generators $\tau_L^a=\sigma^a/2$ and $\tau_R^A=\sigma^A/2$. This gives
\begin{equation}
\begin{aligned}
D_\mu\Phi&=\partial_\mu\Phi
-ig_LW_{L\mu}^a\tau_L^a\Phi+ig_R\Phi W_{R\mu}^A\tau_R^A,\\
D_\mu\Delta_L&=\partial_\mu\Delta_L
-ig_L[W_{L\mu}^a\tau_L^a,\Delta_L]-ig_{BL}B_\mu\Delta_L,\\
D_\mu\Delta_R&=\partial_\mu\Delta_R
-ig_R[W_{R\mu}^A\tau_R^A,\Delta_R]-ig_{BL}B_\mu\Delta_R,\\
(D_\mu\Sigma)_{aA}&=\partial_\mu\Sigma_{aA}
+g_L\epsilon_{abc}W_{L\mu}^b\Sigma_{cA}
+g_R\epsilon_{ABC}W_{R\mu}^B\Sigma_{aC}.
\label{eq:covariant-derivatives}
\end{aligned}
\end{equation}
The couplings of $W_L^a,W_R^A,B_\mu$ are $g_L,g_R,g_{BL}$, respectively, with abelian generator $(B-L)/2$. Adjoint indices are summed within each group, with $\epsilon_{123}=+1$. Here $\mu$ is a Lorentz index, and $\sigma^a$ and $\sigma^A$ are Pauli matrices. Before electroweak breaking, the heavy charged states are $W_{R\mu}^{\pm}=(W_{R\mu}^1\mp iW_{R\mu}^2)/\sqrt2$ and the heavy neutral state is $Z_{R\mu}=(g_RW_{R\mu}^3-g_{BL}B_\mu)/\sqrt{g_R^2+g_{BL}^2}$.

In the spherical basis, the bitriplet can be written as
\begin{equation}
 X=\begin{pmatrix}
 \chi^{0*}&\xi^+&\chi^{++}\\
 -\chi^{+*}&\xi^0&\chi^+\\
 \chi^{++*}&-\xi^{+*}&\chi^0
 \end{pmatrix},
 \enspace
 U_C=\frac{1}{\sqrt2}\begin{pmatrix}
 -1&0&1\\
 -i&0&-i\\
 0&\sqrt2&0
 \end{pmatrix},\enspace
 S_{aA}\equiv\Sigma_{aA}=(U_C X U_C^\dagger)_{aA}.
\label{eq:X}
\end{equation}
The unitary matrix $U_C$ converts the spherical field $X$ to the real Cartesian field $S$. Under gauge transformations, $\Phi\mapsto U_L\Phi U_R^\dagger$ and $S\mapsto\mathcal R_LS\mathcal R_R^T$, where $\mathcal R_{L,R}\in\SO(3)$ are the adjoint representations of $U_{L,R}\in\SU(2)_{L,R}$. The columns of $X$ have $Y=(-1,0,+1)$, with $Q=T_L^3+Y$. The conjugate outer columns give the complex triplet $\chi$, and the central column gives the real triplet $\xi$.

An alternative is to identify $\Delta_L$ with the complex GM triplet $\chi$, retaining its Majorana Yukawa coupling. This requires a real $\SU(2)_L$ triplet $(1,3,1,0)$ to play the role of $\xi$.
Left-right parity would then require a real $\SU(2)_R$ triplet $(1,1,3,0)$. Since it carries $B-L=0$, its components have $Y=+1,0,-1$ after $\SU(2)_R\times \mathrm{U}(1)_{B-L}$ breaking. The custodial relations among the scalar couplings must be imposed separately.

In the Pati--Salam model based on $\SU(4)_c\times\SU(2)_L\times\SU(2)_R$ \cite{Pati:1974yy}, the bitriplet $\Sigma$ can be a $(1,3,3)$ or the color singlet in a $(15,3,3)$, since $15=(8,0)\oplus(3,4/3)\oplus(\bar 3,-4/3)\oplus(1,0)$ under $\SU(3)_c\times \mathrm{U}(1)_{B-L}$. The two real triplets of the alternative construction can likewise be embedded in $(1,3,1)$ and $(1,1,3)$, or in $(15,3,1)$ and $(15,1,3)$, respectively.

\subsection{The light bidoublet and fermion masses}

\label{sec:lr-observables}

Bidoublet conjugation is defined by $\widetilde\Phi=\sigma^2\Phi^*\sigma^2$, with one $\sigma^2$ for each $\SU(2)$ index. We write $\Phi$ in terms of two self-dual bidoublets. The even bidoublet is parametrized by $\phi=(\phi^+,\phi^0)^T$, an $\SU(2)_L$ doublet with $Y=1/2$, and $\phi^-=(\phi^+)^*$.
\begin{equation}
\Phi_+=\frac{\Phi+\widetilde\Phi}{\sqrt2},\enspace
\Phi_-=\frac{\Phi-\widetilde\Phi}{i\sqrt2},\enspace
\Phi=\frac{\Phi_++i\Phi_-}{\sqrt2},\quad
\Phi_+=(i\sigma^2\phi^*,\,\phi)
 =\begin{pmatrix}\phi^{0*}&\phi^+\\-\phi^-&\phi^0\end{pmatrix}.
\label{eq:selfdual-bidoublets}
\end{equation}
Both bidoublets are self-dual, $\widetilde{\Phi}_\pm=\Phi_\pm$, and each contains four real degrees of freedom. Under ${\cal C}_\Phi:\Phi\mapsto\widetilde\Phi$, the fields $\Phi_+$ and $\Phi_-$ are even and odd, respectively.

We take $M_-^2$ in Eq.~\eqref{eq:sequestered-potential} to be positive and of order $v_R^2$. With the linear source for $\Phi_-$ set to zero, its tree-level equation admits $\Phi_-=0$. On this branch, $\Phi=\Phi_+/\sqrt2$ and $\Phi_+$ is the GM bidoublet. The resulting kinetic term $\tfrac12\Tr[(D_\mu\Phi_+)^\dagger D^\mu\Phi_+]$ reduces to $(D_\mu\phi)^\dagger D^\mu\phi$ below $M_R$.

The general renormalizable quark interaction can be written as
\begin{equation}
-{\cal L}_{Y,\rm ren}^{q}=
 \bar Q_L\left(Y_q\Phi+\widetilde Y_q\widetilde{\Phi}\right)Q_R+{\rm h.c.}
 \label{eq:quarkY}
\end{equation}
Here $Y_q,\widetilde Y_q$ are independent Yukawa matrices in generation space. The ${\cal C}_\Phi$-invariant limit $Y_q=\widetilde Y_q$ gives $Y_u=Y_d$, requiring an additional flavor structure for realistic fermion masses \cite{DeshpandeLRSM,DukaGluzaZralek,BrancoCrossed}.

The up- and down-type matrices can be separated while retaining ${\cal C}_\Phi$ by using the right-handed adjoint
\begin{equation}
\mathcal T_R=\Delta_R\Delta_R^\dagger
 -\frac12\Tr(\Delta_R\Delta_R^\dagger){\bf1}_2,
 \qquad \mathcal T_R\longmapsto U_R\mathcal T_R U_R^\dagger .
 \label{eq:right-yukawa-spurion}
\end{equation}
The VEV of $\mathcal T_R$ distinguishes the two columns of $\Phi_+$. The effective quark interaction is
\begin{equation}
-{\cal L}_{Y,\rm eff}^{q}=
 \bar Q_L\left[Y_0^q\Phi_+
 +\frac{Y_3^q}{\Lambda_{Fq}^2}\Phi_+\mathcal T_R\right]Q_R+{\rm h.c.}
 \label{eq:effective-quark-yukawa}
\end{equation}
The superscript $q$ identifies the quark sector, and $0,3$ distinguish the singlet and triplet contractions under $\SU(2)_R$. In a Pati--Salam completion, the breaking scale can set $\Lambda_{Fq}$ if the heavy fields that generate this operator are integrated out there. The convention in Eq.~\eqref{eq:deltaR-components} gives $\langle \mathcal T_R\rangle=-v_R^2\sigma^3/4$, and hence
\begin{equation}
Y_u=Y_0^q-\frac{v_R^2}{4\Lambda_{Fq}^2}Y_3^q,\quad
Y_d=Y_0^q+\frac{v_R^2}{4\Lambda_{Fq}^2}Y_3^q,\quad
Y_3^q=\frac{2\Lambda_{Fq}^2}{v_R^2}(Y_d-Y_u).
 \label{eq:effective-up-down-yukawa}
\end{equation}
We take the effective Yukawa matrices as inputs since higher-dimensional terms can compete with the small bottom Yukawa.

The lepton interactions use the same even bidoublet for the Dirac term and the triplets for the Majorana terms,
\begin{equation}
\begin{aligned}
 -{\cal L}_{Y,\rm eff}^{\ell}={}&
 \bar L_L\left[Y_0^\ell\Phi_+
 +\frac{Y_3^\ell}{\Lambda_{F\ell}^2}\Phi_+\mathcal T_R\right]L_R\\
 &+\frac12 L_R^T\mathsf C\,i\sigma^2 f_R\Delta_R L_R
 +\frac12 L_L^T\mathsf C\,i\sigma^2 f_L\Delta_L L_L+\mathrm{h.c.}
\end{aligned}
\label{eq:leptonY}
\end{equation}
Here $\ell$ labels the lepton sector, $\mathsf C$ is the spinor charge conjugation matrix and $f_L,f_R$ are symmetric Majorana Yukawa matrices. We use $\Lambda_{Fq}=\Lambda_{F\ell}=20~\TeV$, with $Y_\nu,Y_e$ the lepton analogues of $Y_u,Y_d$ in Eq.~\eqref{eq:effective-up-down-yukawa}. The Dirac and Majorana mass matrices are $M_D=Y_\nu v_\phi/\sqrt2$, $M_N=f_Rv_R/\sqrt2$ and $M_L=f_Lv_L/\sqrt2$, with $v_\phi=\sqrt2\langle\phi^0\rangle$.

The dimension-five operator $c_{ij}(L_{Li}^T\mathsf C i\sigma^2\sigma^a L_{Lj})S_{aA}\Delta_R^A/\Lambda_{F\ell}$ is also gauge invariant. It contributes to the light-neutrino mass matrix at order $c_{ij}v_Rv_\chi/\Lambda_{F\ell}$, where $i,j$ label lepton flavors. We take $c_{ij}$ sufficiently small so that the mixed type-I and type-II seesaw contributions dominate.

\section{Matching to the Georgi--Machacek model}

\subsection{Scalar potential}
\label{sec:lrgm-potential}

At $M_R$, we choose scalar couplings that conserve CP and obey left-right parity, with a soft mass difference for the triplets. Scalar parity acts as
\begin{equation}
P:\quad
  \Phi\leftrightarrow\Phi^\dagger,\qquad
  \Delta_L\leftrightarrow\Delta_R,\qquad
  S\mapsto S^T.
 \label{eq:parity-action}
\end{equation}
Parity constrains the scalar boundary values at $M_R$, while the gauge and Majorana Yukawa couplings are independent. Under CP, $\Phi,\Delta_{L,R}$ are complex conjugated and $S\mapsto RSR$, with $R=\diag(1,-1,1)$ in the Cartesian adjoint bases.

In the convention of Refs.~\cite{HartlingDecoupling,HartlingGMCALC}, the target low-energy potential is
\begin{equation}
\begin{gathered}
\begin{aligned}
V_{\rm GM}={}&
\frac{\mu_2^2}{2}\Tr(\Phi_+^\dagger\Phi_+)
+\frac{\mu_3^2}{2}\Tr(X^\dagger X)
+\lambda_1[\Tr(\Phi_+^\dagger\Phi_+)]^2\\
&+\lambda_2\Tr(\Phi_+^\dagger\Phi_+)\Tr(X^\dagger X)
+\lambda_3\Tr[(X^\dagger X)^2]
+\lambda_4[\Tr(X^\dagger X)]^2\\
&-\lambda_5\Tr(\Phi_+^\dagger\tau_L^a\Phi_+\tau_R^A)\Tr(X^\dagger t_L^aXt_R^A)\\
&-M_1\Tr(\Phi_+^\dagger\tau_L^a\Phi_+\tau_R^A)S_{aA}-6M_2\det S.
\end{aligned}\\[3pt]
(U_Ct_L^aU_C^\dagger)_{bc}=-i\epsilon_{abc},\qquad
(U_Ct_R^AU_C^\dagger)_{BC}=-i\epsilon_{ABC}.
\end{gathered}
\label{eq:gm-potential}
\end{equation}
The fundamental generators are those of Eq.~\eqref{eq:covariant-derivatives}, and $t_L^a,t_R^A$ are the spin-one generators. The cubic contraction $\Tr(X^\dagger t_L^a X t_R^A) S_{aA}$ is $6\det S$, with $\det X=\det S$ by Eq.~\eqref{eq:X}.

The potential for $\Delta_L$ and $\Delta_R$ is
\begin{equation}
\begin{aligned}
V_\Delta={}&-m_\Delta^2\sum_{i=L,R}\Tr(\Delta_i^\dagger\Delta_i)
 +\rho_1\sum_{i=L,R}[\Tr(\Delta_i^\dagger\Delta_i)]^2\\
&+\rho_2\sum_{i=L,R}|\Tr(\Delta_i^2)|^2
 +\rho_3\Tr(\Delta_L^\dagger\Delta_L)\Tr(\Delta_R^\dagger\Delta_R)\\
&+\rho_4\left[\Tr(\Delta_L^2)[\Tr(\Delta_R^2)]^*+{\rm h.c.}\right].
\end{aligned}
\label{eq:VDelta}
\end{equation}
The restricted potential used for tree-level matching combines $V_\Delta$ with the GM operators of Eq.~\eqref{eq:gm-potential} as
\begin{equation}
\begin{aligned}
V_{\rm LR}^{\rm tree}={}&\widehat V_{\rm GM}+V_\Delta+\delta m_P^2[\Tr(\Delta_L^\dagger\Delta_L)-\Tr(\Delta_R^\dagger\Delta_R)]\\
&+[\alpha_H\Tr(\Phi_+^\dagger\Phi_+)+\kappa_S\Tr(X^\dagger X)]
   \sum_{i=L,R}\Tr(\Delta_i^\dagger\Delta_i)\\
&+\Tr(\Phi_-^\dagger\Phi_-)\biggl[
 \frac{M_-^2}{2}+\lambda_-\Tr(\Phi_-^\dagger\Phi_-)\\
&+\lambda_{+-}\Tr(\Phi_+^\dagger\Phi_+)+\lambda_{-X}\Tr(X^\dagger X)\\
&+\lambda_{-\Delta}\sum_{i=L,R}\Tr(\Delta_i^\dagger\Delta_i)\biggr].
\end{aligned}
\label{eq:sequestered-potential}
\end{equation}
$\widehat V_{\rm GM}$ is the potential in Eq.~\eqref{eq:gm-potential} with the hatted coefficients before the heavy fields are eliminated. The quartic couplings $\alpha_H$ and $\kappa_S$ couple the light bidoublet and the bitriplet, respectively, to the heavy triplets through products of traces. With $\Phi_-=0$, these are the only light-field couplings to the heavy triplets in this potential.

In the general LR potential, the terms involving only $\Phi$ are
\begin{equation}
\begin{aligned}
V_\Phi={}&
-m_1^2\Tr(\Phi^\dagger\Phi)
-m_2^2\left[\Tr(\tPhi\Phi^\dagger)+{\rm h.c.}\right]
+\lambda_\Phi^1[\Tr(\Phi^\dagger\Phi)]^2\\
&+\lambda_\Phi^2\left\{[\Tr(\tPhi\Phi^\dagger)]^2+{\rm h.c.}\right\}
+\lambda_\Phi^3\Tr(\tPhi\Phi^\dagger)
          \Tr(\tPhi^\dagger\Phi)\\
&+\lambda_\Phi^4\Tr(\Phi^\dagger\Phi)
\left[\Tr(\tPhi\Phi^\dagger)+{\rm h.c.}\right].
\end{aligned}
\label{eq:VPhi}
\end{equation}
The remaining interactions between the bidoublet and the heavy triplets are
\begin{equation}
\begin{aligned}
V_{\Phi\Delta}={}&
\alpha_1\Tr(\Phi^\dagger\Phi)(\Tr(\Delta_L^\dagger\Delta_L)+\Tr(\Delta_R^\dagger\Delta_R))\\
&+\alpha_2\left[\Tr(\tPhi\Phi^\dagger)\Tr(\Delta_R^\dagger\Delta_R)+\Tr(\tPhi^\dagger\Phi)\Tr(\Delta_L^\dagger\Delta_L)
  +{\rm h.c.}\right]\\
&+\alpha_3\left[
\Tr(\Phi\Phi^\dagger\Delta_L\Delta_L^\dagger)
+\Tr(\Phi^\dagger\Phi\Delta_R\Delta_R^\dagger)\right]\\
&+\left[
\beta_1\Tr(\Phi\Delta_R\Phi^\dagger\Delta_L^\dagger)
+\beta_2\Tr(\tPhi\Delta_R\Phi^\dagger\Delta_L^\dagger)
+\beta_3\Tr(\Phi\Delta_R\tPhi^\dagger\Delta_L^\dagger)
+{\rm h.c.}\right],
\end{aligned}
\label{eq:VPhiDeltaExtra}
\end{equation}
Together, $V_\Delta$, $V_\Phi$ and $V_{\Phi\Delta}$ contain the 17 operators built from the conventional bidoublet and triplets that are invariant under CP and scalar parity.

Equation~\eqref{eq:X} gives $\Tr[(X^\dagger X)^n]=\Tr[(S^TS)^n]$ for $n=1,2$. The four independent renormalizable terms in the pure bitriplet potential are
\begin{equation}
 V_S=\frac{m_S^2}{2}\Tr(S^TS)-6M_{2S}\det S
 +\lambda_{S1}[\Tr(S^TS)]^2+\lambda_{S2}\Tr[(S^TS)^2].
 \label{eq:complete-pure-sigma-basis}
\end{equation}

Scalar parity takes $\Phi_+\mapsto\Phi_+^\dagger$, $\Phi_-\mapsto-\Phi_-^\dagger$ and $S\mapsto S^T$. The mixed Hermitian bidoublet bilinears in the singlet and $(3,3)$ channels acquire a minus sign, with the left and right indices interchanged for $(3,3)$. Their contractions with $\Tr(S^TS)$, $S_{aA}$ or $\Tr(X^\dagger t_L^aXt_R^A)$ are parity odd. The allowed interactions are therefore diagonal in the bidoublet index,
\begin{equation}
\begin{aligned}
 V_{\Phi S}={}&\sum_{i=\pm}\Bigl[
 M_{1,i}\Tr(\Phi_i^\dagger\tau_L^a\Phi_i\tau_R^A)S_{aA}\\
 &+\lambda_i^{(1)}\Tr(\Phi_i^\dagger\Phi_i)\Tr(S^TS)\\
 &+\lambda_i^{(5)}\Tr(\Phi_i^\dagger\tau_L^a\Phi_i\tau_R^A)
                          \Tr(X^\dagger t_L^aXt_R^A)\Bigr].
\end{aligned}
\label{eq:complete-phi-sigma-basis}
\end{equation}
The sum runs over the two self-dual bidoublets. The superscripts $(1)$ and $(5)$ identify the quartic contractions multiplying $\lambda_2$ and $\lambda_5$ in Eq.~\eqref{eq:gm-potential}, respectively.

For the interactions between the triplets and the bitriplet we use Cartesian components $\Delta_L=\Delta_L^a\sigma^a/\sqrt2$ and $\Delta_R=\Delta_R^A\sigma^A/\sqrt2$. The quartic coupling $\kappa_2$ contracts the symmetric traceless parts of the triplet and bitriplet bilinears, so each contraction subtracts one third of the trace product. The parity-invariant potential is
\begin{equation}
\begin{aligned}
 V_{\Delta S}={}&\kappa_1\Tr(S^TS)\sum_{i=L,R}\Tr(\Delta_i^\dagger\Delta_i)\\
 &+\kappa_2\Bigl[\Delta_L^{a*}(SS^T)_{ab}\Delta_L^b
               +\Delta_R^{A*}(S^TS)_{AB}\Delta_R^B\\
 &-\frac13\Tr(S^TS)\sum_{i=L,R}\Tr(\Delta_i^\dagger\Delta_i)\Bigr]\\
 &+\Bigl[\mu_{\Delta\Sigma}\Delta_L^{a*}S_{aA}\Delta_R^A
    +\frac{\eta_{\Delta\Sigma}}{2}\epsilon_{abc}\epsilon_{ABC}
       \Delta_L^{a*}S_{bB}S_{cC}\Delta_R^A
    +{\rm h.c.}\Bigr].
\end{aligned}
\label{eq:complete-delta-sigma-basis}
\end{equation}
Scalar parity gives both traceless contractions a common boundary value $\kappa_2$ at $M_R$. When they run independently, $\kappa_{R2}$ denotes the right-handed coefficient.

Equations~\eqref{eq:complete-pure-sigma-basis}--\eqref{eq:complete-delta-sigma-basis} contain $4+6+4=14$ operators. Together with the 17 terms in the bidoublet and triplet potential, these give 31 operators invariant under CP and left-right parity, or 32 coefficients after including $\delta m_P^2(\Tr(\Delta_L^\dagger\Delta_L)-\Tr(\Delta_R^\dagger\Delta_R))$. The tensor products account for all allowed contractions. With ordered pairs denoting $\SU(2)_L\times\SU(2)_R$ representations, the symmetric tensor square is
\begin{equation}
\operatorname{Sym}^2(3,3)=
 (1,1)\oplus(1,5)\oplus(5,1)\oplus(5,5)\oplus(3,3).
 \label{eq:symmetric-bitriplet-product}
\end{equation}
The first and last representations combine with the singlet and $(3,3)$ parts of a bidoublet bilinear, producing the two quartics for each allowed pair in Eq.~\eqref{eq:complete-phi-sigma-basis}. The $(5,1)$ and $(1,5)$ pieces give the two traceless contractions in the $\kappa_2$ term. The $(3,3)$ piece contracts with $\Delta_L^{a*}\Delta_R^A$ in the $\eta_{\Delta\Sigma}$ term.

With all other fields fixed, the additional symmetry ${\cal C}_\Phi$ sends the $\alpha_3$ contraction to the $\alpha_1$ contraction minus itself and exchanges the $\beta_2$ and $\beta_3$ contractions. Its invariant subspace obeys $\alpha_3=0$, $\beta_2=\beta_3$ and leaves 29 independent couplings before the soft mass is added. The symmetry allows the $\beta_1$ term, whose small coefficient is an independent input. The gauge and Yukawa interactions used here preserve ${\cal C}_\Phi$ and hence $\Phi_-\mapsto-\Phi_-$, even though their counterterms need not respect the scalar parity relations.

For the reference potential in Eq.~\eqref{eq:sequestered-potential}, the $\Phi_+$ couplings in Eq.~\eqref{eq:complete-phi-sigma-basis} read $M_{1,+}=-\widehat M_1$, $\lambda_+^{(1)}=\widehat\lambda_2$ and $\lambda_+^{(5)}=-\widehat\lambda_5$. The minus signs follow from the definition of $V_{\rm GM}$ in Eq.~\eqref{eq:gm-potential}. The reference potential is even under $\Delta_L\mapsto-\Delta_L$ for $\mu_{\Delta\Sigma}=\eta_{\Delta\Sigma}=\beta_{1,2,3}=0$, so $v_L=0$ is a solution. The right-handed traceless coupling is separately set to $\kappa_{R2}^{\rm tree}=0$. The lepton benchmark restores a small $\beta_1$ to induce $v_L$.

\subsection{Tree-level matching and alignment}
\label{sec:lrgm-tree}

The aligned vacuum of the light scalar potential preserves the diagonal custodial group. We write its VEVs and triplet mixing parameter as
\begin{equation}
\begin{gathered}
 \vev{\Phi_+}=\frac{v_\phi}{\sqrt2}{\bf1}_2,\qquad
 \vev{X}=v_\chi{\bf1}_3,\qquad
 v_{\rm EW}^2\equiv v^2=v_\phi^2+8v_\chi^2,\\[3pt]
 s_H\equiv\sin\theta_H=\frac{2\sqrt2v_\chi}{v},\qquad
 c_H\equiv\cos\theta_H=\frac{v_\phi}{v}.
 \end{gathered}
 \label{eq:gm-vacuum-definitions}
\end{equation}
In the renormalizable GM theory, the aligned vacuum gives $v^2=(\sqrt2G_F)^{-1}$ and $\rho=1$ at tree level. Here $G_F$ is the Fermi constant, and $s_H^2$ is the triplet fraction of $v^2$. In the full LR model, the light gauge bosons mix with $W_R$ and $Z_R$. For $v_L=0$ and $v_R\gg v$, diagonalizing the gauge boson mass matrices obtained from Eq.~\eqref{eq:covariant-derivatives} gives
\begin{equation}
 \Delta\rho_{\rm tree}
 \equiv \frac{m_W^2}{m_Z^2\cos^2\theta_W}-1
 =\frac{v^2}{4v_R^2}
 \left[\frac{g_R^4}{(g_R^2+g_{BL}^2)^2}-2\right]
 +\mathcal O\!\left(\frac{v^4}{v_R^4}\right),
\label{eq:rho-gauge-mixing}
\end{equation}
where $\cos^2\theta_W=g_L^2/(g_L^2+g_Y^2)$. At fixed $v$, the leading correction is independent of $v_\chi$ and falls as $1/v_R^2$.

The Cartesian VEV $\langle S_{aA}\rangle=v_\chi\delta_{aA}$ preserves $\mathcal R_L=\mathcal R_R$, so stationarity of the custodial potential reduces to two singlet equations.

In the reference potential of Eq.~\eqref{eq:sequestered-potential}, take $\kappa_{R2}=\rho_4=0$ and set the linear sources of the heavy bidoublet and left triplet to zero. At the aligned vacuum, the stationarity condition for $\Delta_R^0$ and the two heavy masses are
\begin{equation}
\begin{gathered}
 m_\Delta^2+\delta m_P^2=\rho_1v_R^2+\alpha_Hv_\phi^2+3\kappa_Sv_\chi^2,\qquad
 m_{r_R}^2=2\rho_1v_R^2,\\[3pt]
 M_{\Delta_L}^2=-m_\Delta^2+\delta m_P^2+\frac{\rho_3v_R^2}{2}
                 +\alpha_Hv_\phi^2+3\kappa_Sv_\chi^2 .
\end{gathered}
\label{eq:reference-heavy-stationarity}
\end{equation}

The radial fluctuation is defined by $\Delta_R^0=(v_R+r_R+\cdots)/\sqrt2$, and $m_{r_R}^2$ is its curvature at fixed light fields. The quadratic and linear terms in $r_R$ are
\begin{equation}
\begin{aligned}
 V\supset{}&\frac12m_{r_R}^2r_R^2+v_Rr_R\left[
 \alpha_H\bigl(\Tr(\Phi_+^\dagger\Phi_+)-v_\phi^2\bigr)
 +\kappa_S\bigl(\Tr(X^\dagger X)-3v_\chi^2\bigr)\right].
\end{aligned}
\label{eq:radial-current}
\end{equation}
At zero external momentum, integrating out the radial mode lowers the potential by the square of its linear source divided by $2m_{r_R}^2$. Including the direct mass shifts from $\alpha_H$ and $\kappa_S$, the matched coefficients at $M_R$ are
\begin{equation}
\begin{gathered}
 \bigl(\mu_2^2-\widehat\mu_2^2,\,\mu_3^2-\widehat\mu_3^2\bigr)
 =\frac{m_\Delta^2+\delta m_P^2}{\rho_1}(\alpha_H,\kappa_S),
 \\[3pt]
 \bigl(\lambda_1-\widehat\lambda_1,\,
       \lambda_2-\widehat\lambda_2,\,
       \lambda_4-\widehat\lambda_4\bigr)
 =-\frac{v_R^2}{2m_{r_R}^2}
   \bigl(\alpha_H^2,2\alpha_H\kappa_S,\kappa_S^2\bigr),
 \\[3pt]
 \lambda_3=\widehat\lambda_3,\qquad \lambda_5=\widehat\lambda_5,\qquad
 M_1=\widehat M_1,\qquad M_2=\widehat M_2.
\end{gathered}
\label{eq:radial-thresholds}
\end{equation}
The quartic threshold is negative semidefinite and has rank one if either $\alpha_H$ or $\kappa_S$ is nonzero. In an electroweak-symmetric background, the first line of Eq.~\eqref{eq:reference-heavy-stationarity} reduces to $m_\Delta^2+\delta m_P^2=\rho_1v_R^2$, and the mass shifts reduce to $\alpha_Hv_R^2$ and $\kappa_Sv_R^2$. Higher-dimensional operators are suppressed for momenta and electroweak scales well below the heavy masses, whereas the renormalizable threshold can remain finite at fixed $m_{r_R}/v_R$.

Inverting Eq.~\eqref{eq:radial-thresholds} for the hatted coefficients brings the full tree-level potential to the form
\begin{equation}
\begin{aligned}
 V_{\rm LR}^{\rm tree}={}&V_{\rm GM}
 +\rho_1\Biggl[\Tr(\Delta_R^\dagger\Delta_R)-\frac{v_R^2}{2}\\
 &+\frac{\alpha_H}{2\rho_1}\bigl(\Tr(\Phi_+^\dagger\Phi_+)-v_\phi^2\bigr)
 +\frac{\kappa_S}{2\rho_1}\bigl(\Tr(X^\dagger X)-3v_\chi^2\bigr)\Biggr]^2\\
 &+\Tr(\Delta_L^\dagger\Delta_L)
 \bigl[-m_\Delta^2+\delta m_P^2+\rho_3\Tr(\Delta_R^\dagger\Delta_R)\\
 &+\alpha_H\Tr(\Phi_+^\dagger\Phi_+)+\kappa_S\Tr(X^\dagger X)\bigr]\\
 &+\rho_1[\Tr(\Delta_L^\dagger\Delta_L)]^2
  +\rho_2\sum_{i=L,R}|\Tr(\Delta_i^2)|^2\\
 &+\Tr(\Phi_-^\dagger\Phi_-)\biggl[
 \frac{M_-^2}{2}+\lambda_-\Tr(\Phi_-^\dagger\Phi_-)\\
&+\lambda_{+-}\Tr(\Phi_+^\dagger\Phi_+)+\lambda_{-X}\Tr(X^\dagger X)\\
&+\lambda_{-\Delta}\sum_{i=L,R}\Tr(\Delta_i^\dagger\Delta_i)\biggr]+\mathrm{const.}
\end{aligned}
\label{eq:tree-reference-square}
\end{equation}
For nonnegative $\alpha_H,\kappa_S$ and quartic couplings involving $\Phi_-$, with $\rho_1,\rho_2,\rho_3>0$, $M_-^2>0$ and $\delta m_P^2>m_\Delta^2$, every extra field-dependent term is nonnegative. At the aligned vacuum, the two light traces are $v_\phi^2$ and $3v_\chi^2$, while $\Tr(\Delta_R^\dagger\Delta_R)=v_R^2/2$. The conditions $\Delta_L=\Phi_-=0$ and $\Tr(\Delta_R^2)=0$ also hold. The extra terms therefore vanish, so a local GM minimum is also a local minimum of the full LR tree-level potential. If the light physical squared masses are positive, these conditions also ensure positivity of the full physical scalar spectrum.

The isolated bitriplet illustrates how the light potential can favor alignment. Setting the bidoublet to zero gives
\begin{equation}
\left.V_{\rm GM}\right|_{\Phi_+=0}=\frac{\mu_3^2}{2}\Tr(S^TS)+\lambda_4[\Tr(S^TS)]^2
+\lambda_3\Tr[(S^TS)^2]-6M_2\det S.
\label{eq:Spotential}
\end{equation}
A signed $\SO(3)_L\times\SO(3)_R$ singular-value decomposition gives $S=\operatorname{diag}(s_1,s_2,s_3)$ and retains the determinant sign. At fixed $r^2=\sum_i s_i^2$,
\begin{equation}
\sum_i s_i^4\geq\frac{r^4}{3},\qquad
|\det S|\leq\left(\frac{r^2}{3}\right)^{3/2}.
\label{eq:alignment-inequalities}
\end{equation}
Both bounds are saturated for equal singular-value magnitudes, giving the sufficient conditions for angular alignment and boundedness from below
\begin{equation}
\lambda_3\geq0,\qquad M_2\geq0,\qquad
 (\lambda_3,M_2)\neq(0,0),\qquad
 \lambda_4+\frac{\lambda_3}{3}>0.
 \label{eq:global-angular-alignment-gm}
\end{equation}

For $M_2>0$, the cubic term selects the positive-determinant branch. Independent left and right rotations take its minimum to $S=(r/\sqrt3)\mathbf1_3$, which preserves the diagonal custodial group. For $M_2=0$ and $\lambda_3>0$, the two determinant-sign branches are degenerate disconnected orbits, each with a representative that preserves the diagonal group. If both angular coefficients vanish, every direction is degenerate. Along the isotropic direction, the radial potential becomes
\begin{equation}
\left.V_{\rm GM}\right|_{\Phi_+=0,\ S=r\mathbf1_3/\sqrt3}
=\frac{\mu_3^2}{2}r^2+
\left(\lambda_4+\frac{\lambda_3}{3}\right)r^4-\frac{2M_2}{\sqrt3}r^3.
\label{eq:isotropic-radial-potential}
\end{equation}
For $\mu_3^2<0$, the isotropic radial potential has a minimum at nonzero $r$. These angular conditions are sufficient for the isolated bitriplet. The scalar benchmark of Table~\ref{tab:benchmarkinputs} is tested in the full light potential, including the bidoublet, and Appendix~\ref{app:restrictedmatching} checks its full LR Hessian.

For the full light scalar sector, we use the neutral-field convention $\phi^0=(v_\phi+\phi^{0,r}+i\phi^{0,i})/\sqrt2$, $\chi^0=v_\chi+(\chi^{0,r}+i\chi^{0,i})/\sqrt2$ and $\xi^0=v_\chi+\xi^{0,r}$. Superscripts $r,i$ denote canonically normalized real and imaginary fluctuations. The singlet mixing convention is
\begin{equation}
 \begin{pmatrix}h\\ H\end{pmatrix}
 =\begin{pmatrix}\cos\alpha&-\sin\alpha\\\sin\alpha&\cos\alpha\end{pmatrix}
  \begin{pmatrix}H_1^0\\ H_1^{0\prime}\end{pmatrix},\qquad
 \tan 2\alpha=\frac{2{\cal M}_{12}^2}{{\cal M}_{22}^2-{\cal M}_{11}^2}.
\label{eq:gm-singlet-mixing}
\end{equation}
Here $H_1^0=\phi^{0,r}$ and $H_1^{0\prime}=\xi^{0,r}/\sqrt3+\sqrt{2/3}\,\chi^{0,r}$ are the doublet and bitriplet custodial singlets. The indices $i,j=1,2$ on ${\cal M}_{ij}^2$ follow that basis order. In $H_n^Q$, $n$ is the custodial-multiplet dimension and $Q$ the electric charge. The lighter and heavier singlets are $h$ and $H$, while $m_3$ and $m_5$ denote the common triplet and quintuplet masses, respectively.
The stationarity conditions eliminate $\mu_2^2,\mu_3^2$, giving the masses and the singlet mass matrix \cite{HartlingDecoupling}
\begin{equation}
\begin{aligned}
m_5^2&=\frac{M_1v_\phi^2}{4v_\chi}+12M_2v_\chi
       +\frac32\lambda_5v_\phi^2+8\lambda_3v_\chi^2,\\
m_3^2&=\left(\frac{M_1}{4v_\chi}+\frac{\lambda_5}{2}\right)v^2,\\
{\cal M}_{11}^2&=8\lambda_1v_\phi^2,\\
{\cal M}_{12}^2&=\frac{\sqrt3}{2}v_\phi[-M_1+4(2\lambda_2-\lambda_5)v_\chi],\\
{\cal M}_{22}^2&=\frac{M_1v_\phi^2}{4v_\chi}-6M_2v_\chi+8(\lambda_3+3\lambda_4)v_\chi^2.
\end{aligned}
\label{eq:gm-tree-spectrum}
\end{equation}

\subsection{Custodial breaking and quadratic matching}

The $\Delta_R$ VEV selects the hypercharge direction, allowing the $Y=0$ and $Y=1$ GM triplets to acquire different masses. The coupling $\kappa_S$ shifts their common mass, while the symmetric traceless term of Eq.~\eqref{eq:complete-delta-sigma-basis}, with right-handed coefficient $\kappa_{R2}$, gives
\begin{equation}
\delta V_{\rm split}=
  \frac{\kappa_{R2}v_R^2}{12}
  \sum_a\left(S_{a1}^2+S_{a2}^2-2S_{a3}^2\right),\qquad
m_{Y=\pm1}^2-m_{Y=0}^2=\frac12\kappa_{R2}v_R^2.
\label{eq:split}
\end{equation}
The splitting grows as $v_R^2$ at fixed $\kappa_{R2}$, even when parity relates the two traceless couplings.

Keeping the leading term of the inverse heavy-mass expansion, the $\mu_{\Delta\Sigma}$ and $\eta_{\Delta\Sigma}$ terms in Eq.~\eqref{eq:complete-delta-sigma-basis} give the threshold from $\Delta_L$ exchange,
\begin{equation}
\Delta V=-\frac{1}{M_{\Delta_L}^2}
 \sum_a\left|\left(\mu_{\Delta\Sigma}S_{aA}+\frac{\eta_{\Delta\Sigma}}{2}
   \epsilon_{abc}\epsilon_{ABC}S_{bB}S_{cC}\right)\Delta_R^A\right|^2.
\label{eq:delta-sigma-combined-threshold}
\end{equation}
Here $M_{\Delta_L}$ includes the mass induced by $v_R$. The two sources generate noncustodial quadratic and quartic terms of order $|\mu_{\Delta\Sigma}|^2v_R^2/M_{\Delta_L}^2$ and $|\eta_{\Delta\Sigma}|^2v_R^2/M_{\Delta_L}^2$, respectively. Their interference is proportional to $\det S$ by the identity $\epsilon_{abc}S_{aD}S_{bB}S_{cC}=(\det S)\epsilon_{DBC}$. It shifts the custodial cubic coupling by
\begin{equation}
\delta M_2=\frac{\operatorname{Re}
 (\mu_{\Delta\Sigma}^*\eta_{\Delta\Sigma})v_R^2}
 {6M_{\Delta_L}^2}.
 \label{eq:delta-m2-source-interference}
\end{equation}

Gauge loops generate $\kappa_{R2}$ independently of these two sources. The $\SU(2)_R$ block of the field-dependent gauge boson mass matrix is
\begin{equation}
\begin{aligned}
({\cal M}_R^2)^{AB}={}&g_R^2\delta^{AB}
 \bigl[\Tr(S^TS)+2\Tr(\Delta_R^\dagger\Delta_R)\bigr]\\
 &-g_R^2\bigl[(S^TS)_{AB}+2\operatorname{Re}(\Delta_R^{A*}\Delta_R^B)\bigr]+\cdots .
\end{aligned}
 \label{eq:field-dependent-wr-mass}
\end{equation}
The ellipsis omits terms irrelevant to the pure right-handed gauge contribution.
The divergent vector contribution, proportional to $3\Tr[({\cal M}_R^2)^2]/2$, yields
\begin{equation}
\begin{gathered}
(16\pi^2)\beta_V\big|_{\Sigma^2\Delta_R^2,\,g_R^4}
 =6g_R^4\left[\Delta_R^{A*}(S^TS)_{AB}\Delta_R^B
 +\Tr(S^TS)\Tr(\Delta_R^\dagger\Delta_R)\right],\\[3pt]
(16\pi^2)\beta_{\kappa_{R2}}\big|_{g_R^4}=6g_R^4,
 \qquad
 (16\pi^2)\beta_{\kappa_{R1}}\big|_{g_R^4}=8g_R^4.
\end{gathered}
\label{eq:gauge-portal-divergence}
\end{equation}
Here $\kappa_{R1}=\kappa_S$ at tree level, $\beta_c=dc/d\ln\mu$ and $\beta_V=\sum_c\beta_c\,\partial V/\partial c$. These pure-gauge terms generate $\kappa_{R1}$ and $\kappa_{R2}$ under running even when their boundary values vanish.

At zero external momentum, the heavy $W_R$ and $Z_R$ contribute the following quadratic terms to the Landau-gauge Coleman--Weinberg potential in the modified minimal subtraction ($\overline{\rm MS}$) scheme at scale $\mu$,
\begin{equation}
\begin{aligned}
 m_{W_R}^2&=\frac12g_R^2v_R^2,\qquad
 m_{Z_R}^2=(g_R^2+g_{BL}^2)v_R^2,\\
 \delta m_{Y=\pm1}^2&=\frac{3g_R^4v_R^2}{32\pi^2}
 \left(\ln\frac{m_{W_R}^2}{\mu^2}+2\ln\frac{m_{Z_R}^2}{\mu^2}-1\right),\\
 \delta m_{Y=0}^2&=\frac{3g_R^4v_R^2}{16\pi^2}
 \left(\ln\frac{m_{W_R}^2}{\mu^2}-\frac13\right),\\
 \Delta_g&=\delta m_{Y=\pm1}^2-\delta m_{Y=0}^2
 =\frac{3g_R^4v_R^2}{32\pi^2}
 \left(2\ln\frac{m_{Z_R}^2}{\mu^2}-\ln\frac{m_{W_R}^2}{\mu^2}-\frac13\right).
\end{aligned}
\label{eq:heavy-vector-threshold-definitions}
\end{equation}
At fixed gauge couplings and $v_R$, integrating the one-loop pure-gauge term from $\Lambda$ to $\mu$ gives
\begin{equation}
\kappa_{R2}(\mu)=\kappa_{R2}(\Lambda)
 +\frac{6g_R^4}{16\pi^2}\ln\frac{\mu}{\Lambda}.
 \label{eq:kappa-leading-log}
\end{equation}
The mass-splitting term $\kappa_{R2}v_R^2/2$ and the heavy gauge threshold $\Delta_g$ then have opposite $\ln\mu$ derivatives, $+3g_R^4v_R^2/(16\pi^2)$ and $-3g_R^4v_R^2/(16\pi^2)$, respectively. The running of $\kappa_{R2}$ thus cancels the logarithm in the heavy gauge threshold. The mass-splitting condition fixes the finite part of $\kappa_{R2}$ once the other quadratic thresholds are specified, and the quartic thresholds enter separately.

Below $M_R$, hypercharge breaks custodial symmetry in the scalar EFT \cite{BlasiYagyu,KeeshanLoganPilkington,ChowdhuryGMOneLoop}. We run the low-energy potential in Eq.~\eqref{eq:general-triplet-potential} from the GM boundary at the electroweak scale to $M_R$, where the difference between the squared masses of the complex triplet $\chi$ and the real triplet $\xi$ obeys
\begin{equation}
 \Delta_{\rm EFT}(M_R)\equiv [m_\chi^2-2m_\xi^2]_{M_R}=\frac12\kappa_{R2}(M_R)v_R^2+\Delta_g(M_R)+\Delta_{\rm other}(M_R).
 \label{eq:renormalized-quadratic-matching}
\end{equation}
The right-hand side contains the tree-level splitting in Eq.~\eqref{eq:split}, the heavy gauge threshold in Eq.~\eqref{eq:heavy-vector-threshold-definitions} and the other heavy quadratic thresholds. The custodial-singlet part of the gauge threshold, $(2\delta m_{Y=\pm1}^2+\delta m_{Y=0}^2)/3$, shifts the matching relation for the common bitriplet mass parameter $\widehat\mu_3^2$. Before electroweak breaking, the squared masses of the hypercharge triplets are $m_\chi^2$ and $2m_\xi^2$ with the kinetic normalization of Appendix~\ref{app:general-triplet-rge}. Table~\ref{tab:restricteduvlifts} uses the equivalent notation $\Delta_{\rm EFT}=-2\delta_1$ from Eq.~\eqref{eq:custodial-rge-deltas}.

\section{Low-energy scalar phenomenology}

\subsection{Scan parameters}
\label{sec:scan-setup}

We scan seven inputs of the custodial GM EFT at the electroweak scale with $m_h=125.09~\GeV$ fixed. The variables $x_1,x_2,x_M$ rescale the H5plane benchmark inputs \cite{IsmailLoganWu}. The parameter ranges are
\begin{equation}
\begin{alignedat}{2}
 200~\GeV&\leq m_5\leq3000~\GeV,  &\qquad 0&{}<s_H\leq0.50,\\
 0.5&\leq x_1,x_2\leq1.5,          & 0&\leq x_M\leq0.50,\\
 -0.50&\leq\lambda_3\leq0.50,      & 0&\leq\lambda_4\leq0.50 .
\end{alignedat}
\label{eq:gm-scan-ranges}
\end{equation}

The corresponding GM couplings are
\begin{equation}
 \lambda_2=0.4\frac{m_5}{1~\TeV}x_2,\qquad
 M_1=\frac{\sqrt2s_H(m_5^2+v^2)}{v}x_1,\qquad M_2=x_MM_1 .
 \label{eq:h5plane-deformation}
\end{equation}
The masses $m_5$ and $m_h$ fix $\lambda_5$ and $\lambda_1$, respectively, through Eq.~\eqref{eq:gm-tree-spectrum}. Stationarity of Eq.~\eqref{eq:gm-potential} at the VEVs of Eq.~\eqref{eq:gm-vacuum-definitions} fixes $\mu_2^2,\mu_3^2$.

\subsection{Theoretical and experimental constraints}
\label{sec:gm-constraints}

We require a stationary electroweak vacuum, positive physical scalar squared masses, boundedness from below along all GM scalar-field directions and tree-level perturbative unitarity \cite{AokiKanemura,HartlingDecoupling}. We also compare the custodial vacuum with other neutral extrema \cite{HartlingGMCALC,BairiAhriche}.

For rare $B$ decays we require $2.53\leq10^9\mathcal B(B_s\to\mu^+\mu^-)\leq4.15$ and $2.92\leq10^4\mathcal B(B\to X_s\gamma)\leq4.06$, the $3\sigma$ ranges of the 2026 Particle Data Group (PDG) averages \cite{PDG2026}. For the oblique parameter $S_{\rm oblique}$ \cite{PeskinTakeuchi1990,PeskinTakeuchi1992}, we impose the PDG $1\sigma$ range $-0.063\leq S_{\rm oblique}\leq0.079$. This range follows from the fit with $U=0$ and $T$ profiled (Table~10.8 of Ref.~\cite{PDG2026}).

We impose the 95\% confidence-level HiggsBounds limits and require the HiggsSignals $p$-value at fixed model parameters to satisfy $p_{\rm HS}\geq0.05$ \cite{HiggsBounds5,HiggsSignals,HiggsTools}. For $H_3^\pm$ we apply limits on pair production from the Large Electron--Positron Collider \cite{LEPChargedHiggs} and searches for $t\to H_3^+b$ and $pp\to tbH_3^\pm$.

For points passing these constraints, we apply searches for charged $H_5$ states in vector boson fusion (VBF) and Drell--Yan (DY) production. With $\mathcal B_{WW}=\mathcal B(H_5^{++}\to W^+W^+)$, $\mathcal B_{WZ}=\mathcal B(H_5^+\to W^+Z)$ and $\sigma_{\rm assoc}=\sigma(H_5^{++}H_5^-)+\sigma(H_5^{--}H_5^+)$, the predicted rates divided by the observed limits are

\begin{equation}
\begin{alignedat}{2}
 r_{WZ}&=\frac{s_H^2\sigma_{\rm VBF}(H_5^\pm jj;\,s_H=1)\mathcal B_{WZ}}
                {\sigma^{95}_{WZ}},
 &\quad r_{WW}&=\frac{s_H^2\sigma_{\rm VBF}(H_5^{\pm\pm}jj;\,s_H=1)\mathcal B_{WW}}
                         {\sigma^{95}_{WW}},\\[4pt]
 r_{\rm DY}&=\frac{\sigma_{\rm DY}(H_5^{++}H_5^{--})\mathcal B_{WW}^2}{\sigma^{95}_{\rm DY}},
 &\quad r_{\rm assoc}&=\frac{\sigma_{\rm assoc}\mathcal B_{WW}\mathcal B_{WZ}}{\sigma^{95}_{\rm assoc}}.
\end{alignedat}
\label{eq:h5-vbf-ratios}
\end{equation}
Here $j$ denotes a jet and $\sigma^{95}$ is the observed upper limit at 95\% confidence.

We compare next-to-next-to-leading-order (NNLO) VBF rates \cite{LHCHXSWG4} with the CMS and ATLAS limits \cite{CMSChargedVBF,ATLASGMVBF}, and next-to-leading-order (NLO) quantum chromodynamics (QCD) rates for DY pair and associated production \cite{GMNLO} with the ATLAS limits \cite{ATLASDoublyWW}. We interpolate the observed limits tabulated in HEPData \cite{HEPData} within the published mass ranges \cite{ATLASGMVBFHEPData,CMSChargedVBFHEPData}. For degenerate charged states with both branching fractions close to unity, we also use the ATLAS combined limit \cite{ATLASGMVBF}. Appendix~\ref{app:signal-inputs} gives the rate uncertainties and the applicability criteria. A point with applicable searches is excluded when any rate band lies wholly above its limit, and passes when all bands lie below their limits. We distinguish bands that cross a limit from gaps in search coverage or rate information.

\subsection{Higgs couplings and charged quintuplet states}
\label{sec:gm-higgs-couplings}

\begin{figure}[!b]\centering
\includegraphics[width=0.88\linewidth]{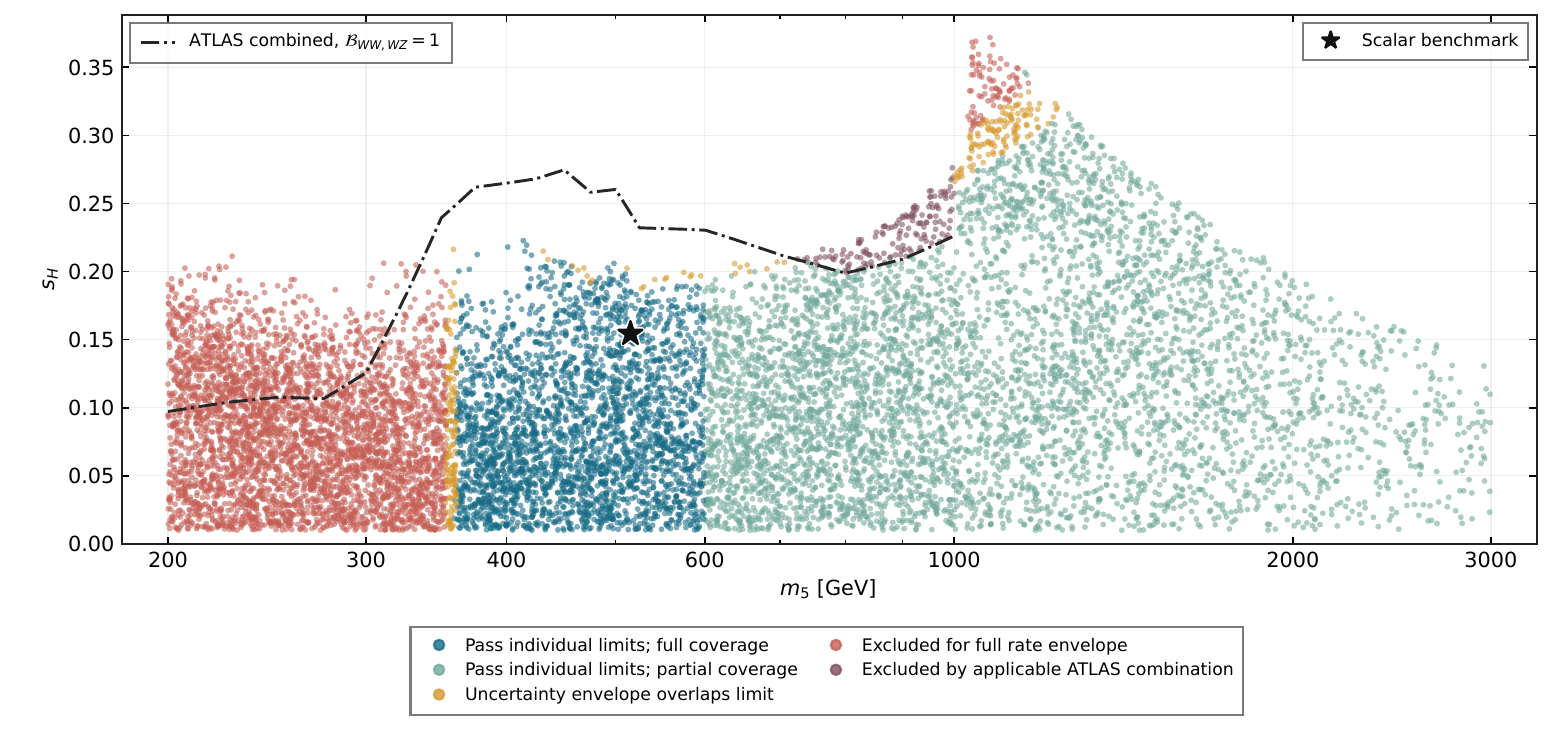}
\caption{Searches for charged $H_5$ states in the $(m_5,s_H)$ plane after the common constraints of Sec.~\ref{sec:gm-constraints}. Full coverage means that all six individual searches apply. The dash-dotted curve is the ATLAS combination for degenerate charged states with $\mathcal B_{WW}=\mathcal B_{WZ}=1$. The star marks the scalar benchmark of Table~\ref{tab:benchmarkinputs}.}
\label{fig:chargedscan}
\end{figure}

The DY searches in Fig.~\ref{fig:chargedscan} probe low $m_5$ even at small $s_H$, since the pair production cross section depends on $m_5$ and the electroweak charges. The lowest $m_5$ in our scan that passes every applicable search is $359~\GeV$, while points whose predicted rate band overlaps an observed limit extend down to $353~\GeV$. The DY limits used here end at $600~\GeV$. By contrast, VBF, whose cross section grows as $s_H^2$, probes larger triplet VEVs. All points in Fig.~\ref{fig:chargedscan} with $1.25~\TeV\leq m_5\leq3~\TeV$ satisfy the applicable VBF limits. The upper edge in $s_H$ falls roughly as $1/m_5$. For $m_5\gg m_W$ and $\mathcal B_{WW}\simeq1$, $\Gamma_{H_5^{++}}/m_5\simeq (m_5s_H)^2/(16\pi v^2)$, so the $5\%$ width requirement for the VBF searches gives $m_5s_H\lesssim390~\GeV$.

\begin{figure}[!t]
\centering
\includegraphics[width=\linewidth]{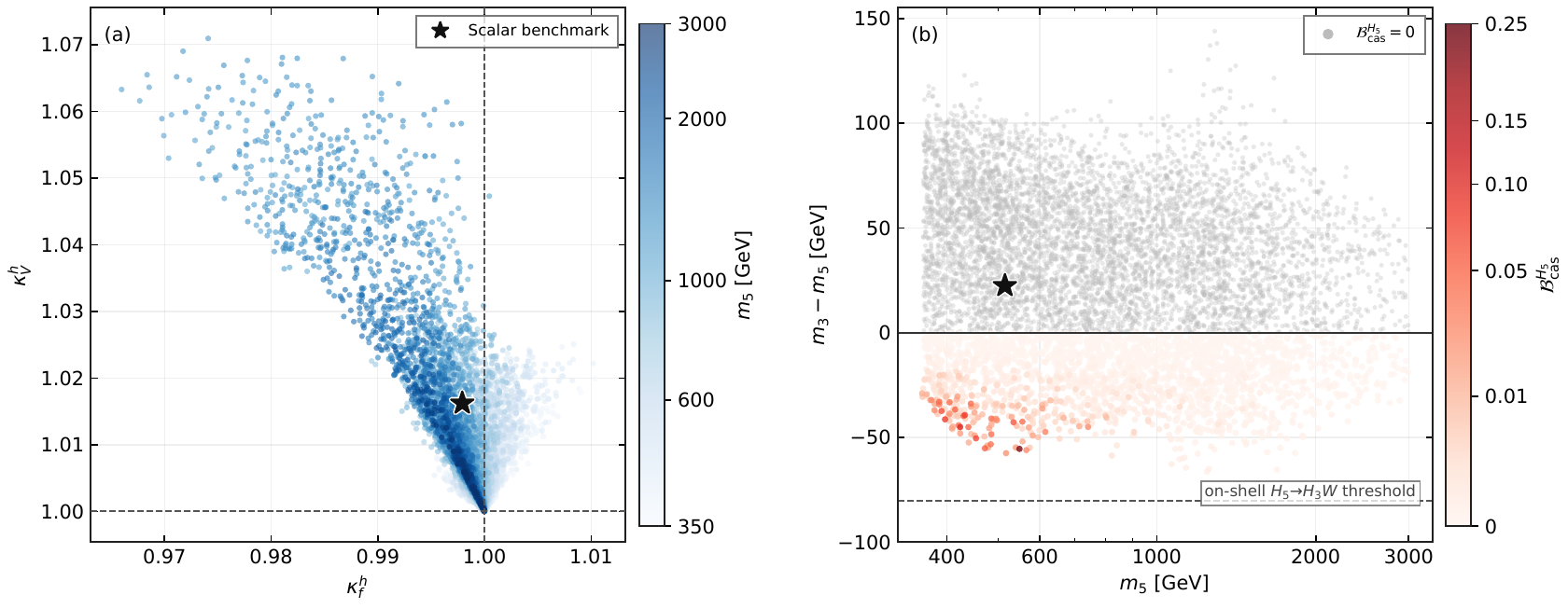}
\caption{Points passing the applicable searches in Fig.~\ref{fig:chargedscan} with both charged $H_5$ widths below $5\%$ of $m_5$. (a) Couplings of the $125~\GeV$ Higgs, colored by $m_5$, with dashed lines at the SM values. (b) Mass difference $m_3-m_5$. The color gives the larger of the inclusive $H_3$ cascade branching fractions for $H_5^+$ and $H_5^{++}$, denoted by $\mathcal B_{\rm cas}^{H_5}$. Gray denotes zero. The dashed line marks the $H_3W$ threshold. The star marks the scalar benchmark.}
\label{fig:higgscouplings}
\end{figure}

Figure~\ref{fig:higgscouplings} shows the Higgs couplings and cascade decays for points passing the applicable searches with both charged $H_5$ widths below $5\%$ of $m_5$. The combined CMS limit on $s_H$ \cite{CMSChargedVBF,CMSChargedVBFHEPData} further constrains the overlap region in Fig.~\ref{fig:chargedscan} while leaving this sample unchanged. The tree-level Higgs coupling modifiers in panel~(a) are \cite{HartlingDecoupling}
\begin{equation}
\kappa_f^h=\frac{\cos\alpha}{c_H},\qquad
 \kappa_V^h=c_H\cos\alpha-\sqrt{\frac{8}{3}}s_H\sin\alpha,\qquad
 c_H=\sqrt{1-s_H^2}.
 \label{eq:light-higgs-couplings}
\end{equation}
Here $f$ is an SM fermion and $V=W,Z$. For $\sin\alpha<0$, the triplet component of $h$ adds to its weak-boson coupling, whereas the fermions couple only to its doublet component \cite{LoganRoy,HartlingDecoupling}. For $\lvert\kappa_f^h-1\rvert<0.01$, the enhancement of the $hVV$ coupling in our low-energy GM scan reaches $6.4\%$ at $m_5\simeq1.29~\TeV$. The benchmark in Table~\ref{tab:benchmarkinputs}, which satisfies perturbative unitarity up to $15~\TeV$, gives a $1.62\%$ enhancement.

The sample in Fig.~\ref{fig:higgscouplings}(b) satisfies $m_5<m_3+m_W$ and $m_5<2m_3$, so the on-shell $H_3W$ and $H_3H_3$ cascades are closed. For most points $\mathcal B_{WW}\mathcal B_{WZ}>0.99$. At fixed mass the partial widths for $H_5^{++}\to W^+W^+$ and $H_5^+\to W^+Z$ scale as $s_H^2$, so an off-shell cascade can compete at small $s_H$. At $m_5=549~\GeV$ and $s_H=0.011$, about $60\%$ of $H_5^{++}H_5^-$ pairs decay to $W^+W^+W^-Z$. We denote this final state and its charge conjugate by $WWWZ$.

\subsection{Benchmark spectra and LR matching}
\label{sec:benchmarks}

\begin{table}[!tbp]
\centering\small
\renewcommand{\arraystretch}{1.04}
\input{story_benchmarks}
\caption{GM benchmark inputs and derived quantities, with $\kappa_\gamma^h=[\Gamma(h\to\gamma\gamma)/\Gamma(h\to\gamma\gamma)_{\rm SM}]^{1/2}$. The HiggsBounds entry is the largest ratio of the predicted signal rate to the observed upper limit among the analyses selected by expected sensitivity. Each charged rate ratio is the largest among the applicable limits for that production mode, evaluated at the upper edge of the predicted rate band. Equations~\eqref{eq:light-higgs-couplings} and \eqref{eq:h5-vbf-ratios} define the other coupling modifiers and the charged rate ratios.}
\label{tab:benchmarkinputs}
\end{table}

Table~\ref{tab:benchmarkinputs} gives the GM benchmark used for the LR matching. Its $s_H=0.154$ lies below the combined VBF limit $s_H^{95}=0.243$. With $\lambda_3<0$, we test alignment in the full light-field potential rather than using the sufficient conditions for the isolated bitriplet. The aligned orbit gives the lowest energy found, and the physical squared masses are positive (Appendix~\ref{app:angular-alignment}).

The benchmark satisfies boundedness from below and scalar contact unitarity at the scales tested between $\mu_{\rm EW}=246.22~\GeV$ and $M_R=15~\TeV$ (Appendix~\ref{app:general-triplet-rge}). We use the LR inputs
\begin{equation}
\begin{gathered}
M_R=v_R=15~\TeV,\qquad m_{r_R}=M_-=M_{\Delta_L}=20~\TeV,\\
\alpha_H=10^{-4},\qquad \kappa_S=2\times10^{-4},\qquad
\mu_{\Delta\Sigma}=\eta_{\Delta\Sigma}=0,\\
(g_Y,g_R,g_{BL})(M_R)=(0.366653,0.653,0.443094),\\
(m_{W_R},m_{Z_R})=(6.926,11.84)~\TeV .
\end{gathered}
\label{eq:common-lr-inputs}
\end{equation}
At $M_R$ the evolved $g_L=0.6378$ differs from the input $g_R=0.653$. For these inputs, Eq.~\eqref{eq:rho-gauge-mixing} gives $\Delta\rho_{\rm tree}\simeq-1.03\times10^{-4}$. We match the LR tree-level potential to the electroweak GM benchmark in Table~\ref{tab:benchmarkinputs} (Sec.~\ref{sec:lrgm-tree}). The Hessian of this potential confirms an aligned local minimum (Appendix~\ref{app:restrictedmatching}).

The separate match of the triplet mass splitting in Table~\ref{tab:restricteduvlifts} uses the EFT evolved to $M_R$. At that scale the one-loop heavy gauge threshold $\Delta_g=1.02950\times10^5~\GeV^2$ alone would be canceled by $\kappa_{R2}=-9.15111\times10^{-4}$. Solving Eq.~\eqref{eq:renormalized-quadratic-matching} gives the~finite~matching~coefficient
\begin{equation}
\kappa_{R2}^{\rm match}(M_R)=-\frac{2}{v_R^2}
 \left[\Delta_g(M_R)+\Delta_{\rm other}(M_R)-\Delta_{\rm EFT}(M_R)\right].
 \label{eq:benchmark-quadratic-match}
\end{equation}
We retain the heavy gauge contribution as the only finite threshold from heavy fields, taking $\Delta_{\rm other}(M_R)=0$ and the vanishing scalar couplings in Eq.~\eqref{eq:common-lr-inputs} as boundary values. Matching the evolved splitting $\Delta_{\rm EFT}(M_R)$ increases $\lvert\kappa_{R2}^{\rm match}\rvert$ by $4.35\%$ relative to the value needed to cancel the heavy gauge threshold alone. The coefficients $\delta_2,\ldots,\delta_7$ in Table~\ref{tab:restricteduvlifts} come from EFT evolution alone.

To study how a mass difference affects the alignment at the electroweak scale, we perturb the GM potential of Table~\ref{tab:benchmarkinputs} by a traceless mass term. Allowing $v_\chi=\langle\chi^0\rangle$ and $v_\xi=\langle\xi^0\rangle$ to vary independently, we obtain
\begin{equation}
 \delta V=\frac{\Delta m_{\rm test}^2}{3}
 \left[\Tr(\chi^\dagger\chi)-\Tr(\xi^2)\right],\qquad
 \left.(v_\chi-v_\xi)\right|_{\rm linear}
 =-\frac{\Delta m_{\rm test}^2}{m_5^2}\,v_\chi^{(0)},
\label{eq:quadratic-vacuum-response}
\end{equation}
where $v_\chi^{(0)}$ and $m_5$ are the aligned tree-level values. The perturbation sources only $H_5^0=(\sqrt2\,\xi^{0,r}-\chi^{0,r})/\sqrt3$ at first order. For this weak-scale test we use the numerical value of $\Delta_{\rm EFT}(M_R)$ as the perturbation, $\Delta m_{\rm test}^2=-4.482\times10^3~\GeV^2$, with all other GM parameters held fixed. Minimizing the perturbed potential gives $v_\chi-v_\xi=0.225~\GeV$, close to the linear estimate of $0.227~\GeV$. All ten physical light-field curvatures remain positive.

\section{Probes of the left-right sector}

\subsection{Resonant production of quintuplet pairs}

\label{sec:lr-resonant-production}

The right-handed gauge current allows for resonant $H_5$ pair production in addition to the electroweak channels of the GM model. The bitriplet kinetic term $\frac12(D_\mu\Sigma)_{aA}(D^\mu\Sigma)_{aA}$ gives this current
\begin{equation}
{\cal L}_{\Sigma}\supset
 -\frac{g_R}{2}W_{R\mu}^B\epsilon_{ABC}
 \Sigma_{aA}\overleftrightarrow{\partial^\mu}\Sigma_{aC}.
 \label{eq:sigma-right-current}
\end{equation}
Here $F\overleftrightarrow{\partial_\mu}G=F\partial_\mu G-(\partial_\mu F)G$. The charged states obey
\begin{equation}
H_5^{++}=\chi^{++},\qquad
 H_5^+=\frac{\chi^+-\xi^+}{\sqrt2},\qquad
 \xi^-=\frac{-H_5^-+c_HH_3^-+s_HG^-}{\sqrt2}.
 \label{eq:h5-charged-decomposition}
\end{equation}
$G^-$ denotes the charged electroweak Goldstone mode. The coefficients of the scalar momentum difference in the vector--scalar vertices have magnitudes
\begin{equation}
\left|g_{W_RH_5^{++}H_5^-}\right|=\frac{g_R}{\sqrt2},
 \qquad
 \left|g_{Z_RH_5^{++}H_5^{--}}\right|
 =\frac{g_R^2}{\sqrt{g_R^2+g_{BL}^2}}.
 \label{eq:lr-h5-gauge-vertices}
\end{equation}
\begin{samepage}
The charged vertex remains nonzero as $s_H\to0$ because the $H_5^-$ component of $\xi^-$ is fixed. In the custodial limit, the tree-level partial widths are
\begin{equation}
\begin{aligned}
 \Gamma(W_R^+\to H_5^{++}H_5^-)
 &=\frac{g_R^2m_{W_R}}{96\pi}\left(1-\frac{4m_5^2}{m_{W_R}^2}\right)^{3/2},\\
 \Gamma(Z_R\to H_5^{++}H_5^{--})
 &=\frac{g_R^4m_{Z_R}}{48\pi(g_R^2+g_{BL}^2)}\left(1-\frac{4m_5^2}{m_{Z_R}^2}\right)^{3/2}.
 \label{eq:wr-h5-partial-width}
\end{aligned}
\end{equation}

\par
\end{samepage}

The custodial quintuplet is the symmetric spin-two component of $3\otimes3$. The aligned vacuum identifies the left and right Cartesian axes. In this common basis, exchange of the two spin-one factors equates the projected left and right generators, so each is $J^a/2$, where $J^a=T_L^a+T_R^a$ generates the diagonal custodial group. The $W_R$ transitions from custodial charge $0$ to $1$ and from $1$ to $2$ thus have ladder factors $\sqrt6$ and $2$, while the diagonal $Z_R$ couplings are proportional to charge. For degenerate $H_5$ states, the two channels of each parent have equal phase space. At tree level and neglecting mixing between light and heavy gauge bosons,
\begin{equation}
\frac{\Gamma(W_R^+\to H_5^+H_5^0)}{\Gamma(W_R^+\to H_5^{++}H_5^-)}
=\frac32,\qquad
\frac{\Gamma(Z_R\to H_5^{++}H_5^{--})}{\Gamma(Z_R\to H_5^+H_5^-)}
=4.
\label{eq:lr-h5-partner-ratios}
\end{equation}

For unitary right-handed quark mixing and with all three generations treated as massless in the hadronic width, the inclusive tree-level hadronic width is $3g_R^2m_{W_R}/(16\pi)$, summed over up-type $u_i$ and down-type $d_j$ flavors. Thus
\begin{equation}
R_5\equiv\frac{\Gamma(W_R^+\to H_5^{++}H_5^-)}{\sum_{i,j}\Gamma(W_R^+\to u_i\bar d_j)}
=\frac1{18}\left(1-\frac{4m_5^2}{m_{W_R}^2}\right)^{3/2}.
\label{eq:lr-h5-reduced-rate}
\end{equation}
In the narrow-width approximation, the ratio of the corresponding inclusive resonant cross sections equals $R_5$. At fixed masses the ratio is independent of $g_R$ and $s_H$. It approaches $1/18$ for $m_5\ll m_{W_R}$ and vanishes at the $2m_5$ threshold through the $P$-wave phase space factor.

Including the $H_5^{\pm\pm}$ and $H_5^\mp$ decays gives
\begin{equation}
pp\to W_R^+\to H_5^{++}H_5^-
 \to (W^+W^+)(W^-Z),\qquad
R_{WWWZ}=R_5\,\mathcal B_{WW}\mathcal B_{WZ}.
\label{eq:lr-h5-wwwz-cascade}
\end{equation}
The off-shell cascades in Fig.~\ref{fig:higgscouplings}(b) can reduce $\mathcal B_{WW}\mathcal B_{WZ}$ at small $s_H$, even though the production vertex remains nonzero. For the scalar benchmark in Table~\ref{tab:benchmarkinputs}, the same-sign $WW$ and $WZ$ channels nearly saturate the $H_5^{\pm\pm}$ and $H_5^\mp$ widths, respectively, giving $R_{WWWZ}=5.37\%$ in Eq.~\eqref{eq:lr-h5-wwwz-cascade}. The $H_5^+H_5^0$ channel can also yield $WWWZ$, with resonances in $W^+Z$ and $W^+W^-$ rather than in $W^+W^+$ and $W^-Z$ \cite{HartlingDecoupling}.

For the cascade in Eq.~\eqref{eq:lr-h5-wwwz-cascade}, we use the $W_R$ inputs of Eq.~\eqref{eq:common-lr-inputs} and set the right-handed quark mixing matrix $V_R^q$ equal to the CKM matrix without additional phases. For the heavy-neutrino masses in Table~\ref{tab:matterinputs}, the total width is about $4\%$ of $m_{W_R}$, including the leptonic and scalar contributions in Eqs.~\eqref{eq:wr-lepton-inclusive} and \eqref{eq:wr-light-custodial-widths}. Using the NLO QCD production rates \cite{KriewaldLRNLO} and branching fraction in Appendix~\ref{app:signal-inputs}, we obtain the cross sections for that cascade summed over both charges, before $W,Z$ decays and detector selection
\begin{equation}
\sigma_{14}(WWWZ)=9.74\times10^{-4}~{\rm fb},
\qquad \sigma_{100}(WWWZ)=31.9~{\rm fb}.
 \label{eq:wr-visible-rates}
\end{equation}

The subscripts on $\sigma$ denote the proton collider energies in $\TeV$.
At $14~\TeV$, the large parton distribution function (PDF) uncertainty makes the central rate an order-of-magnitude estimate. The $W^\pm W^\pm$ and $W^\mp Z$ invariant masses peak near $m_5$, while a resonance in $m_{WWWZ}$ near $m_{W_R}$ distinguishes the signal from nonresonant GM pair production \cite{GMNLO}. These mass peaks can be sought at FCC-hh, the hadron mode of the Future Circular Collider \cite{FutureHiggsColliders}, and at the Super Proton--Proton Collider \cite{SPPCOverview}.

Direct limits on $W_R$ depend on the right-handed quark mixing matrix and on the scalar channels open in its decay \cite{FerrandoLR}. Under the published assumptions, $m_{W_R}=6.93~\TeV$ lies above the reach of the quoted $\ell N$ searches \cite{CMSWRRun2,CMSWRTauRun2}. It is within the ATLAS dijet mass range \cite{ATLASHighMassDijet}, where the bound depends on the light-jet rate and acceptance. Searches for heavy neutrinos offer another probe \cite{NemevsekFCC}. A joint flavor test requires the contributions from heavy scalars and flavor operators \cite{BertoliniFlavor,DekensLR}.

\subsection{Neutrino masses, lepton flavor and lepton number}

\label{sec:lfv}

The lepton inputs in Table~\ref{tab:matterinputs} are specified separately from the scalar matching. The heavy-neutrino masses also enter the $W_R$ width. The $B-L=2$ triplets couple directly to lepton pairs, while the bitriplet has no renormalizable lepton Yukawa coupling. We denote the Pontecorvo--Maki--Nakagawa--Sakata matrix by $U_{\rm PMNS}$ and the right-handed lepton mixing matrix by $V_R^\ell$. In the PDG convention, $\theta_{ij}$ are mixing angles, $\delta_{\rm CP}$ is the Dirac phase, $\alpha_{21,31}$ are Majorana phases and $\Delta m_{ij}^2=m_{\nu_i}^2-m_{\nu_j}^2$. Flavor indices refer to $e,\mu,\tau$.

\begin{table}[!tbp]
\centering\small
\input{story_matter_inputs}
\caption{Lepton benchmark inputs in the PDG convention. The oscillation parameters lie within the NuFIT~6.1 $3\sigma$ ranges for normal ordering with Super-Kamiokande atmospheric data \cite{NuFIT6}.}
\label{tab:matterinputs}
\end{table}

While $v_L=0$ in the reference scalar potential, a small $\beta_1$ induces a nonzero $v_L$ in the lepton benchmark,
\begin{equation}
\begin{gathered}
V_{\beta_1}=\beta_1\Tr(\Phi\Delta_R\Phi^\dagger\Delta_L^\dagger)+\mathrm{h.c.},
\qquad \Phi=\Phi_+/\sqrt2 .\\[3pt]
v_L=-\frac{\beta_1v_\phi^2v_R}{4M_{\Delta_L}^2},
 \qquad
 \delta\lambda_1=-\frac{\beta_1^2v_R^2}{32M_{\Delta_L}^2}.
\end{gathered}
\label{eq:beta1-interface}
\end{equation}
With $\alpha_3=\beta_2=\beta_3=0$, the required $\beta_1$ leaves the scalar spectrum positive and gives a negligible shift in $\lambda_1$ (Appendix~\ref{app:restrictedmatching}).

In the charged-lepton mass basis, $U_{\rm PMNS}^Tm_\nu U_{\rm PMNS}=D_\nu$ and $(V_R^\ell)^TM_NV_R^\ell=D_N$, where $D_\nu=\diag(m_{\nu_i})$ and $D_N=\diag(M_{N_i})$ are the light and heavy diagonal mass matrices. We choose $V_R^\ell=U_{\rm PMNS}^*$ and reconstruct $f_L,f_R$ independently. For the Dirac mass term from Eq.~\eqref{eq:leptonY}, the $(\nu_L,N_R^c)$ basis has diagonal blocks $M_L$ and $M_N^*$ and off-diagonal blocks $M_D^*$ and $M_D^\dagger$, where $c$ denotes charge conjugation. The type-I and type-II relation $m_\nu\simeq M_L-M_D^*(M_N^*)^{-1}M_D^\dagger$ \cite{MohapatraSenjanovicMixing,HosteinsSeesaw,LuoLiuCancellation,DuGMNeutrino} then gives
\begin{equation}
\begin{gathered}
 M_N=U_{\rm PMNS}D_N U_{\rm PMNS}^T,\qquad
 m_\nu=U_{\rm PMNS}^*D_\nu U_{\rm PMNS}^\dagger,\\[4pt]
 f_R=\frac{\sqrt2}{v_R}M_N,\qquad
 f_L=\frac{\sqrt2}{v_L}\bigl[m_\nu+M_D^*(M_N^*)^{-1}M_D^\dagger\bigr].
\end{gathered}
\label{eq:seesaw-cancel}
\end{equation}
The light-neutrino masses fixed by Table~\ref{tab:matterinputs} are $(0.0100,0.0132,0.0511)~\mathrm{eV}$. They arise from partial cancellation of the type-I and type-II terms, with small mixing between light and heavy neutrinos.

For the normalization in Eq.~\eqref{eq:leptonY}, tree-level $\Delta_R^{++}$ exchange gives \cite{CiriglianoLFV,BonillaLFV,DevDoublyCharged}
\begin{equation}
\begin{aligned}
\mathcal B(\mu\to3e)
&\simeq\frac{|(f_R)_{ee}(f_R)_{e\mu}^*|^2}{64G_F^2m_{\Delta_R^{++}}^4}\\
&\simeq1.93\times10^{-14}
\left(\frac{|(f_R)_{ee}(f_R)_{e\mu}|}{5.19\times10^{-3}}\right)^2
\left(\frac{20~\TeV}{m_{\Delta_R^{++}}}\right)^4.
\end{aligned}
\label{eq:mu3e}
\end{equation}
For equal triplet masses the smaller left-handed Yukawas suppress $\Delta_L$ exchange. The tree-level estimate from scalar exchange is below the SINDRUM bound of $10^{-12}$ \cite{SINDRUMMu3e} and within the range targeted by Mu3e Phase~I, whose design single-event sensitivity is $2\times10^{-15}$ \cite{Mu3eTDR}. For comparison, the gauge-boson and heavy-triplet dipoles \cite{BarryRodejohann} give $\mathcal B(\mu\to e\gamma)=1.71\times10^{-15}$ (Appendix~\ref{app:signal-inputs}), below the current MEG~II limit and its projected sensitivity \cite{MEGII2025}.

For $^{136}\mathrm{Xe}$ neutrinoless double beta decay ($0\nu\beta\beta$), we include light- and heavy-neutrino exchange, heavy $\Delta_R^{++}$ exchange and mixed currents, with their interference \cite{CiriglianoMaster,deVriesLRBeta}. For the hadronic inputs of Ref.~\cite{NuDoBe} (Appendix~\ref{app:signal-inputs}), the shell-model, quasiparticle random-phase and interacting-boson matrix elements give half-lives of $(1.47,0.940,1.58)\times10^{27}~\mathrm{yr}$, respectively. They exceed the KamLAND-Zen lower bound of $3.8\times10^{26}~\mathrm{yr}$ \cite{KamLANDZen2025} and lie within the ten-year nEXO reach of $1.35\times10^{28}~\mathrm{yr}$ \cite{nEXOSensitivity}, both at the 90\% confidence level.

\section{Conclusions}
To understand the origin of the global $\SU(2)_L\times\SU(2)_R$ symmetry in the Georgi--Machacek model scalar potential, we propose to promote the global $\SU(2)_R$ symmetry to a gauge symmetry in the framework of the left-right symmetric model. We discuss a typical realization of the Georgi--Machacek type extension of the left-right symmetric model, in which the triplet VEVs can reach tens of GeV. Their alignment would not spoil $\rho\approx 1$ at tree level, while gauge boson mixing in the full LR model induces a correction of order $v^2/v_R^2$.

In addition to the scalar potential for the left-right symmetric model involving $\Delta_L$ and $\Delta_R$, a tree-level custodial-preserving part of the scalar potential can be constructed for the bitriplet and the self-dual bidoublet, which can give an aligned local minimum for both of them. The quartic terms proportional to $\alpha_H$ and $\kappa_S$ preserve the custodial GM potential at tree level, and the scalar benchmark realizes an aligned local minimum of the full tree-level LR potential. Right-handed gauge loops regenerate the coupling $\kappa_{R2}$, and the heavy gauge threshold contributes to the difference in squared masses between the two triplets.

Among the GM points that pass the applied constraints, some have enhanced Higgs couplings to weak bosons and nearly SM-like fermion couplings. Same-sign $WW$ and $WZ$ usually dominate the decays of $H_5^{\pm\pm}$ and $H_5^\pm$, respectively, with off-shell cascades becoming competitive at small triplet VEVs. The right-handed current relates the partial widths of each heavy gauge boson into different $H_5$ pairs. The $W_R$ channel gives a distinct four-boson resonance with the same-sign $WW$ and $WZ$ invariant masses near $m_5$, a target for searches at a $100~\TeV$ hadron collider.

In the lepton sector, the benchmark estimates for $\mu\to3e$, $\mu\to e\gamma$ and $0\nu\beta\beta$ satisfy the current bounds. Mu3e Phase~I can probe the tree-level $\mu\to3e$ estimate, and with the reference hadronic inputs the $^{136}\mathrm{Xe}$ half-life lies within the reach of nEXO.

Note that in the simplest construction, custodial symmetry is not imposed on the scalar sector involving $\Delta_L$ and $\Delta_R$ of the left-right model. As noted in Sec.~\ref{sec:lr-scalar-multiplets}, an alternative realization of the Georgi--Machacek extension involving $\Delta_L$ and $\Delta_R$ is possible without introducing a bitriplet. Such an extension can preserve the custodial symmetry for the full tree-level scalar potential. We will discuss the relevant phenomenology in our subsequent study. The full one-loop threshold corrections to the scalar potential, together with vacuum stability and flavor constraints for the matched LR parameters, will also be studied in future work.

\FloatBarrier
\appendix
\addtocontents{toc}{\protect\lrgmAppendixContents}
\makeatletter
\let\lrgm@seccntformat\@seccntformat
\newcommand{\lrgm@appendix@section}{Appendix~\thesection\quad}
\renewcommand{\@seccntformat}[1]{%
  \ifcsname lrgm@appendix@#1\endcsname
    \csname lrgm@appendix@#1\endcsname
  \else
    \lrgm@seccntformat{#1}%
  \fi}
\makeatother

\section{Vacuum checks}
\label{app:restrictedmatching}

\subsection{The LR benchmark}

For the tree-level construction, we use the GM coefficients at the electroweak scale in Table~\ref{tab:benchmarkinputs} as the target, with the mass inputs and the couplings $\alpha_H,\kappa_S$ in Eq.~\eqref{eq:common-lr-inputs}. With $\rho_1=\rho_2=8/9$, $\rho_3=1$, $\lambda_-=0.1$ and $\lambda_{+-}=\lambda_{-X}=\lambda_{-\Delta}=0$, Eqs.~\eqref{eq:reference-heavy-stationarity} and \eqref{eq:radial-thresholds} fix $m_\Delta^2,\delta m_P^2$ and the hatted GM coefficients. The Hessian of the full potential in 29 real scalar directions has six gauge zero modes and 23 positive physical eigenvalues, the smallest being $1.565\times10^4~\GeV^2$. Eliminating the heavy fluctuations at zero momentum gives the GM Hessian.

With $\alpha_3=\beta_2=\beta_3=0$, adding $\beta_1=-1.80\times10^{-4}$ gives a stationary point at $v_L\simeq10^{-4}~\GeV$, with $|\delta\lambda_1|<6\times10^{-10}$. All 23 physical Hessian eigenvalues remain positive, and the smallest is unchanged at the quoted precision. The source mixes the heavy doubly charged scalars through $\beta_1v_\phi^2/4\simeq-2.7~\GeV^2$, less than $10^{-8}$ of the diagonal squared masses. It leaves $H_5^{++}$ unmixed at this order.

\subsection{The GM vacuum search}
\label{app:angular-alignment}

For the benchmark in Table~\ref{tab:benchmarkinputs}, we minimize $V_{\rm GM}$ over all 13 real field components, including the charged fields and the imaginary parts of $\phi^0$ and $\chi^0$. We start from the origin, aligned configurations of either sign and random field values.

A gauge rotation of the aligned vacuum can give nonzero charged components in a fixed basis. The same $\SU(2)_L$ rotation $U$ must act on both VEVs in Eq.~\eqref{eq:gm-vacuum-definitions}, giving
\begin{equation}
 \vev{\Phi_+}=\frac{v_\phi}{\sqrt2}U,\qquad
 \vev{S_{aA}}=2v_\chi\Tr\!\left(\tau_L^a U\tau_R^A U^\dagger\right).
 \label{eq:aligned-gm-orbit}
\end{equation}
With $U$ fixed by the bidoublet VEV, all lowest-energy configurations found in the search satisfy Eq.~\eqref{eq:aligned-gm-orbit} within numerical precision and represent the same aligned vacuum.

\section{The EFT potential and its running}
\label{app:general-triplet-rge}

\begin{table}[!tbp]
\centering\small
\input{story_matching}
\caption{Matching of the triplet mass splitting and EFT evolution at $M_R$. The match uses Eq.~\eqref{eq:renormalized-quadratic-matching} with $\Delta_{\rm other}=0$. Equation~\eqref{eq:custodial-rge-deltas} defines the $\delta_i$.}
\label{tab:restricteduvlifts}
\end{table}

The EFT fields are the doublet of Eq.~\eqref{eq:selfdual-bidoublets} and the two triplets of Eq.~\eqref{eq:X}. In the convention of Ref.~\cite{BlasiYagyu}, the same triplet components are arranged in $2\times2$ matrices in weak isospin space,
\begin{equation}
\phi=\begin{pmatrix}\phi^+\\\phi^0\end{pmatrix},\qquad
\chi=\begin{pmatrix}\chi^+/\sqrt2&-\chi^{++}\\\chi^0&-\chi^+/\sqrt2\end{pmatrix},\qquad
\xi=\begin{pmatrix}\xi^0/\sqrt2&-\xi^+\\-\xi^-&-\xi^0/\sqrt2\end{pmatrix}.
\label{eq:eft-component-matrices}
\end{equation}
Here $\xi^-=(\xi^+)^*$ and $\xi^0$ is real. The kinetic terms $(D\phi)^\dagger D\phi+\Tr[(D\chi)^\dagger D\chi]+\tfrac12\Tr[(D\xi)^2]$ give canonical normalization for the real fields.

The CP-conserving scalar potential is
\begin{equation}
\begin{aligned}
V_{\rm gen}={}&m_\phi^2\phi^\dagger\phi
+m_\chi^2\Tr(\chi^\dagger\chi)+m_\xi^2\Tr(\xi^2)
+\tilde\mu_1\phi^\dagger\xi\phi
+\tilde\mu_2[\phi^Ti\sigma^2\chi^\dagger\phi+{\rm h.c.}]\\
&+\tilde\mu_3\Tr(\chi^\dagger\chi\xi)+\lambda(\phi^\dagger\phi)^2
+\tilde\rho_1[\Tr(\chi^\dagger\chi)]^2
+\tilde\rho_2\Tr(\chi^\dagger\chi\chi^\dagger\chi)
+\tilde\rho_3\Tr(\xi^4)\\
&+\tilde\rho_4\Tr(\chi^\dagger\chi)\Tr(\xi^2)
+\tilde\rho_5\Tr(\chi^\dagger\xi)\Tr(\xi\chi)
+\sigma_1\Tr(\chi^\dagger\chi)\phi^\dagger\phi
+\sigma_2\phi^\dagger\chi\chi^\dagger\phi\\
&+\sigma_3\Tr(\xi^2)\phi^\dagger\phi
+\sigma_4(\phi^\dagger\chi\xi\phi^c+{\rm h.c.}),
\qquad \phi^c=i\sigma^2\phi^* .
\end{aligned}
\label{eq:general-triplet-potential}
\end{equation}
Tildes distinguish these EFT couplings from the heavy-triplet quartics $\rho_i$ in Eq.~\eqref{eq:VDelta} and the GM quadratic coefficients $\mu_{2,3}^2$ in Eq.~\eqref{eq:gm-potential}. The trilinears $\tilde\mu_i$ have mass dimension one. Before electroweak breaking, the squared mass of the real triplet is $2m_\xi^2$ with the kinetic and potential conventions above.

With canonical kinetic terms and the sign conventions for $M_1,M_2,\lambda_5$ fixed by Eq.~\eqref{eq:gm-potential}, custodial symmetry imposes the relations
\begin{equation}
\begin{gathered}
\begin{aligned}
m_\phi^2&=\mu_2^2,&m_\chi^2&=\mu_3^2,&m_\xi^2&=\frac12\mu_3^2,\\
\tilde\mu_1&=\frac{M_1}{\sqrt2},&
\tilde\mu_2&=\frac{M_1}{2},&
\tilde\mu_3&=-6\sqrt2M_2,\\
\lambda&=4\lambda_1,&
\tilde\rho_1&=4\lambda_4+6\lambda_3,&
\tilde\rho_2&=-4\lambda_3,\\
\tilde\rho_3&=2(\lambda_4+\lambda_3),&
\tilde\rho_4&=4\lambda_4,&
\tilde\rho_5&=4\lambda_3,\\
\end{aligned}\\[4pt]
\begin{alignedat}{2}
 \sigma_1&=4\lambda_2+\lambda_5,\qquad & \sigma_2&=-2\lambda_5,\\
 \sigma_3&=2\lambda_2,                & \sigma_4&=-\sqrt2\lambda_5 .
\end{alignedat}
\end{gathered}
\label{eq:custodial-general-dictionary}
\end{equation}
Departures from these relations are described by seven independent combinations $\boldsymbol\delta=(\delta_1,\ldots,\delta_7)$, which vanish in the custodial limit,
\begin{equation}
\begin{gathered}
\begin{aligned}
\delta_1&=m_\xi^2-\frac12m_\chi^2,&
\delta_2&=\tilde\mu_2-\frac{\tilde\mu_1}{\sqrt2},\\
\delta_3&=\tilde\rho_3-\frac12\tilde\rho_1-\frac14\tilde\rho_2,&
\delta_4&=\tilde\rho_4-\tilde\rho_1-\frac32\tilde\rho_2,\\
\delta_5&=\tilde\rho_5+\tilde\rho_2,&
\delta_6&=\sigma_3-\frac12\sigma_1-\frac14\sigma_2,\\
\end{aligned}\\[3pt]
 \delta_7=\sigma_4-\frac{\sigma_2}{\sqrt2}.
\end{gathered}
\label{eq:custodial-rge-deltas}
\end{equation}

We evolve with fixed light field content up to $M_R$, where we evaluate the retained heavy gauge threshold. At $\mu_{\rm EW}$ we use $(g_1,g_2,g_3)=(0.357,0.653,1.17)$ and $(y_t,y_b,y_\tau)=(0.94,0.016,0.010)/c_H$, with $g_1=g_Y$, $g_2=g_L$ and $g_3^2=4\pi\alpha_s$.
In $\overline{\rm MS}$, the gauge equations are $16\pi^2\beta_{g_i}=b_i g_i^3$, with $(b_1,b_2,b_3)=(47/6,-13/6,-7)$ in the conventions of Sec.~\ref{sec:benchmarks}. The complex and real triplets add $2/3$ and $1/3$ to the SM $b_2$, respectively. The Yukawa equations are
\begin{equation}
\begin{aligned}
16\pi^2\beta_{y_t}
 &=y_t\left(\frac92y_t^2+\frac32y_b^2+y_\tau^2
           -8g_3^2-\frac94g_2^2-\frac{17}{12}g_1^2\right),\\
16\pi^2\beta_{y_b}
 &=y_b\left(\frac92y_b^2+\frac32y_t^2+y_\tau^2
           -8g_3^2-\frac94g_2^2-\frac5{12}g_1^2\right),\\
16\pi^2\beta_{y_\tau}
 &=y_\tau\left(3y_t^2+3y_b^2+\frac52y_\tau^2
           -\frac94g_2^2-\frac{15}{4}g_1^2\right).
\end{aligned}
\label{eq:eft-yukawa-rge}
\end{equation}

For the sixteen scalar coefficients $c$, we use Eqs.~(C4)--(C19) of Ref.~\cite{BlasiYagyu} at $y_\tau=0$, with $\mu_i$ and $\rho_i$ denoted here by $\tilde\mu_i$ and $\tilde\rho_i$, respectively. With $\beta_c=dc/d\ln\mu$, the tau Yukawa additions to $16\pi^2\beta_c$ are $4\lambda y_\tau^2-2y_\tau^4$ for $c=\lambda$ and $2c y_\tau^2$ for $c\in\{\sigma_1,\ldots,\sigma_4,\tilde\mu_1,\tilde\mu_2,m_\phi^2\}$. The Yukawa contribution to $16\pi^2\beta_{\boldsymbol\delta}$ is $(6y_t^2+6y_b^2+2y_\tau^2)(0,\delta_2,0,0,0,\delta_6,\delta_7)$. Thus the retained Yukawa terms modify existing departures from custodial symmetry, while hypercharge drives the one-loop flow away from an initially custodial scalar potential.

To project the general potential onto the custodial limit, we hold $m_\phi^2,\allowbreak m_\chi^2,\allowbreak \tilde\mu_1,\allowbreak \tilde\mu_3,\allowbreak \lambda,\allowbreak \tilde\rho_1,\allowbreak \tilde\rho_2,\allowbreak \sigma_1,\allowbreak \sigma_2$ fixed and determine the remaining custodial coefficients from Eq.~\eqref{eq:custodial-general-dictionary}. The differences between the unprojected and projected couplings give the seven coefficients in Eq.~\eqref{eq:custodial-rge-deltas}. With $r^2=2\phi^\dagger\phi+2\Tr(\chi^\dagger\chi)+\Tr(\xi^2)$, we minimize the normalized custodial quartic $V_{\rm GM}^{(4)}/r^4$ over all scalar-field directions. The Cauchy--Schwarz inequalities then give
\begin{equation}
\begin{aligned}
\frac{V_{\rm gen}^{(4)}}{r^4}\geq{}&
  \min_{\text{field directions}}\left(\frac{V_{\rm GM}^{(4)}}{r^4}\right)
  +\frac{\min(0,\delta_3)}{2}\\
&+\frac{\min(0,\delta_4)+\min(0,\delta_5)+\min(0,\delta_6)}{8}
 -\frac{|\delta_7|}{16}.
\end{aligned}
\label{eq:general-eft-quartic-bound}
\end{equation}
The superscript $(4)$ denotes the quartic part of each potential, and division by $r^4$ removes the overall field magnitude. The factors in the bound follow from $\Tr(\xi^4)=[\Tr(\xi^2)]^2/2$ and the Cauchy--Schwarz inequality at fixed $r$. In particular, $|\phi^\dagger\chi\xi\phi^c+\mathrm{h.c.}|\leq r^4/16$. A positive lower bound is sufficient for boundedness from below at the scale of the projected couplings \cite{HartlingDecoupling}. The benchmark lower bound in Eq.~\eqref{eq:general-eft-quartic-bound} is positive at all tested scales and is smallest at $\mu_{\rm EW}$, where it is $0.0138$.

For the tree-level unitarity test we use the 91 normalized two-scalar states built from the 13 canonically normalized real fields $\varphi_i$. With $i\le j$, $k\le l$ and $\delta_{ij}$ the Kronecker symbol, the contact matrix is

\begin{equation}
{\cal C}_{ij,kl}=
\frac{\partial_i\partial_j\partial_k\partial_l V_{\rm gen}^{(4)}}
{\sqrt{(1+\delta_{ij})(1+\delta_{kl})}},
\qquad \partial_i=\frac{\partial}{\partial\varphi_i}.
\label{eq:eft-contact-matrix}
\end{equation}

In the high-energy limit, keeping only the quartic scalar interactions, the $J=0$ partial-wave matrix is $-{\cal C}/(16\pi)$. Requiring $|\operatorname{Re}a_0|<1/2$ for each eigenvalue $a_0$ of this matrix gives an absolute eigenvalue bound of $8\pi$ on ${\cal C}$, reducing to the standard GM conditions on the custodial surface \cite{AokiKanemura,HartlingDecoupling}. At $M_R$ the largest benchmark eigenvalue in magnitude is $27\%$ of $8\pi$.

\section{Inputs for the phenomenological estimates}
\label{app:signal-inputs}

We use GMCALC~1.5.3 for the spectra and HiggsTools~1.2 with HBDataSet~1.7 and \mbox{HSDataSet}~1.1 for the Higgs constraints. The rates for $h\to\gamma\gamma$ and $h\to Z\gamma$ include charged-particle loops. The $B_s\to\mu^+\mu^-$ branching fraction follows from the GM-to-SM ratio \cite{HartlingIndirect} and the SM branching fraction $3.64\times10^{-9}$ \cite{CzajaMisiak2024}. For the radiative decay, we take $E_\gamma\geq1.6~\GeV$ in the $B$-meson rest frame. The mapping to a charged Higgs boson in a type-I model $\cot\beta=\tan\theta_H$ applies to $B\to X_s\gamma$ in SuperIso \cite{NeshatpourMahmoudi2021} and to the $H_3^\pm$ searches, with GM branching fractions for the latter.

For the VBF rates summed over both charges at $13~\TeV$ we use the PDF4LHC NNLO set with $\alpha_s(m_Z)=0.118$. We add the scale, PDF, $\alpha_s$ and $7\%$ electroweak uncertainties linearly, treating the charges as correlated. For DY we use the PDF4LHC15 NLO 30-eigenvector set and combine the scale envelope with the $68\%$ PDF+$\alpha_s$ error in quadrature \cite{PDF4LHC15}. Scales vary independently by factors $1/2,1,2$ about the pair invariant mass, with the GM branching fractions held fixed.

We interpolate the observed limits linearly. For each search we require $\Gamma_{H_5}/m_5\leq0.05$ and $c\tau_{H_5}\leq1~\mu\mathrm{m}$ for the charged states involved. For degenerate masses between $200$ and $1000~\GeV$, we approximate the unit branching fractions assumed in the ATLAS combination by $\mathcal B_{WW},\mathcal B_{WZ}\geq0.999$. We use the same branching fraction criterion to check the combined CMS limit for $200~\GeV\leq m_5\leq2~\TeV$. Tightening this requirement to $0.9999$ leaves the lowest accepted mass and the largest coupling enhancement quoted in Sec.~\ref{sec:gm-higgs-couplings} unchanged. The $1500~\GeV$ entry in HEPData Table~5 constrains same-sign $WW$ alone \cite{ATLASGMVBFHEPData}.

For $W_R\to\ell N$, unitarity reduces the inclusive sum over charged-lepton flavors to a sum over kinematically accessible heavy neutrinos,
\begin{equation}
\Gamma_{\ell N}^{\rm incl}=\frac{g_R^2m_{W_R}}{48\pi}
\sum_{M_{N_i}<m_{W_R}}\left(1-\frac{M_{N_i}^2}{m_{W_R}^2}\right)^2
 \left(1+\frac{M_{N_i}^2}{2m_{W_R}^2}\right)\simeq29.95~\GeV.
\label{eq:wr-lepton-inclusive}
\end{equation}
We count electroweak Goldstones as longitudinal gauge bosons in the inclusive light-scalar width. In the massless limit the three $\SU(2)_R$ triplets in $\Sigma$ contribute $g_R^2m_{W_R}/(16\pi)$ in total. The light bidoublet width $g_R^2m_{W_R}/(96\pi)$ equals the massless $H_5^{\pm\pm}H_5^\mp$ contribution. We subtract that contribution from the bitriplet sum and restore its exact phase space using Eq.~\eqref{eq:wr-h5-partial-width}, giving
\begin{equation}
\Gamma_{\rm scalar}=\frac{g_R^2m_{W_R}}{16\pi}
 +\Gamma(W_R^+\to H_5^{++}H_5^-).
\label{eq:wr-light-custodial-widths}
\end{equation}
The hadronic width is $176.27~\GeV$, and the total width is $274.4~\GeV$. The branching fraction for the four-boson cascade in Eq.~\eqref{eq:lr-h5-wwwz-cascade} is $3.45\%$.

We compute on-shell $W_R$ production at NLO in QCD using MadGraph5\_aMC@NLO and the LR model of Ref.~\cite{KriewaldLRNLO}. We set $\mu_R=\mu_F=m_{W_R}$, include gluons and the first two quark generations in the initial state, and rescale the rate by $g_R^2$ at fixed mass. For the 30-eigenvector PDF4LHC15 NLO set, we combine the symmetric Hessian PDF error in quadrature with the $\alpha_s$ envelope about the central value. Scale variation is quoted separately.
\begin{equation}
\begin{aligned}
 \sigma_{14}(W_R^++W_R^-)&=2.82\times10^{-2}~{\rm fb}
 {}^{+7.6\%}_{-7.6\%}\big|_{\rm scale}
 {}^{+187.7\%}_{-183.6\%}\big|_{\rm PDF+\alpha_s},\\
 \sigma_{100}(W_R^++W_R^-)&=925~{\rm fb}
 {}^{+1.3\%}_{-1.3\%}\big|_{\rm scale}
 {}^{+2.3\%}_{-2.3\%}\big|_{\rm PDF+\alpha_s}.
 \label{eq:wr-absolute-production}
\end{aligned}
\end{equation}
At $14~\TeV$, the relative PDF uncertainty alone is $183.6\%$, and the rates at $\alpha_s(m_Z)=0.1165$ and $0.1195$ are $0.0392$ and $0.0323~\mathrm{fb}$, respectively. Both exceed the central cross section, so the envelope adds only to the upper error, unlike the symmetric half-difference of Ref.~\cite{PDF4LHC15}. Since the Hessian PDF error exceeds the central rate at $14~\TeV$, we quote it only as an uncertainty estimate.

The Frobenius norm of the type-I contribution is 8.60 times that of the light-neutrino mass matrix. The largest singular values of $f_R,f_L$ and $\Theta=M_DM_N^{-1}$ are $0.471,4.86\times10^{-6},3.33\times10^{-7}$, respectively.
For $\mu\to e\gamma$, we use the dipole contributions from gauge bosons and heavy triplets of Ref.~\cite{BarryRodejohann} with independent $f_L,f_R$ and the degenerate $\Delta_L$ masses of Table~\ref{tab:matterinputs}. The lepton estimates use $g_L(\mu_{\rm EW})=0.653$ and the fixed LR input $g_R(M_R)=0.653$, giving the tree-level mixing angle of the charged gauge bosons $\zeta_{LR}\simeq-(g_L/g_R)v^2/(2v_R^2)=-1.35\times10^{-4}$. At leading order in the mixing between light and heavy neutrinos, the dimensionless dipoles are
\begin{equation}
 G_L^\gamma=(6.994+0.4263i)\times10^{-7},\qquad
 G_R^\gamma=-(1.313+0.03775i)\times10^{-9}.
\label{eq:mu-egamma-dipoles}
\end{equation}
The branching fraction is $\mathcal B(\mu\to e\gamma)=3\alpha_{\rm em}(|G_L^\gamma|^2+|G_R^\gamma|^2)/(2\pi)$, where $\alpha_{\rm em}$ is the electromagnetic fine-structure constant.

For $0\nu\beta\beta$ we neglect mixing between the heavy doubly charged scalar and $H_5^{++}$. We use tree-level matching at $m_W$ in the operator basis of Ref.~\cite{CiriglianoMaster} and evolve the coefficients to $2~\GeV$ with QCD. In our Yukawa convention the heavy-neutrino mass matrix of that reference is $M_{\nu_R}=M_N^\dagger$.

The two dimension-six vector operators couple the same right-handed lepton current to quark currents of opposite chirality \cite{deVriesLRBeta}. In the $(W_L^+,W_R^+)$ basis the charged gauge boson mass matrix $\mathcal M_W^2$ satisfies $(\mathcal M_W^2)_{LR}=-(g_R/g_L)(\mathcal M_W^2)_{LL}$ for aligned VEVs, up to corrections of order $v_L^2/v^2$. For $V_{ud}^L=V_{ud}^R=0.97417$, the ratio of the two coefficients at zero momentum is therefore $C_{VL}^{(6)}/C_{VR}^{(6)}=-(g_L/g_R)(\mathcal M_W^2)_{LR}/(\mathcal M_W^2)_{LL}=1$. With $m_{\beta\beta}=(m_\nu)_{ee}$, we obtain at $m_W$
\begin{equation}
\begin{gathered}
 m_{\beta\beta}=(11.88-0.1188i)~\mathrm{meV},\\
 C_{VL}^{(6)}=C_{VR}^{(6)}=\frac{v^2}{v_R^2}V_{ud}^R(M_N^{-1}M_D^T)_{ee}
 =(8.014-0.01220i)\times10^{-11},\\
 \bigl(C_{1R}^{(9)},C_{1R}^{(9)\prime},C_{4R}^{(9)}\bigr)=
 -(2.732-0.004436i)\times10^{-9}\,(1,1,2).
\end{gathered}
\label{eq:bb-wilson-coefficients}
\end{equation}
For the dimension-nine operators, $R$ denotes the electron chirality and the prime labels the parity partner of the four-quark operator. At $2~\GeV$, $m_{\beta\beta}$ and $C_{VL,VR}^{(6)}$ are unchanged by QCD, and the nonzero dimension-nine coefficients are
\begin{equation}
\begin{gathered}
 C_{1R}^{(9)}=C_{1R}^{(9)\prime}=-(2.228-0.003618i)\times10^{-9},\\
 \bigl(C_{4R}^{(9)},C_{5R}^{(9)}\bigr)=
 -10^{-9}\bigl(4.935-0.008014i,\;2.465-0.004004i\bigr).
\end{gathered}
\label{eq:bb-qcd-coefficients}
\end{equation}

We evaluate the coherent rate of Sec.~4 of Ref.~\cite{CiriglianoMaster} with the reference hadronic low-energy constants of Ref.~\cite{NuDoBe} and phase space scheme A. We set the undetermined scalar couplings $g_1^{\pi N}$ and $g_{1,4,5}^{NN}$ to zero and use the reference vector couplings, $g_A=1.271$ and $g_\nu^{NN}=-92.9~\GeV^{-2}$. With the shell-model matrix elements, the light-neutrino, right-handed electron and magnetic amplitudes are $\mathcal A_\nu=(-1.169+0.01170i)\times10^{-7}$, $\mathcal A_R=-(2.861-0.004647i)\times10^{-8}$ and $\mathcal A_M=(1.460-0.002223i)\times10^{-8}$, respectively.

\acknowledgments

This work was supported by the National Natural Science Foundation of China (Grant Nos. 12447167, 12275067, 12075213 and 12335005), by the Natural Science Foundation for Distinguished Young Scholars of Henan Province under grant number 242300421046, and by the Natural Science Foundation of Henan (Grant Nos. 242300420656 and 252300420938).

\end{document}

%% file: story_benchmarks.tex
\begin{tabular}{lr}
\toprule
Quantity & Value\\
\midrule
\multicolumn{2}{l}{\emph{Independent electroweak inputs}}\\
$m_h$ [GeV] & $125.09$ \\
$m_5$ [GeV] & $515.435$ \\
$s_H$ & $0.154365$ \\
$\lambda_2$ & $0.235525$ \\
$\lambda_3$ & $-0.0915593$ \\
$\lambda_4$ & $0.105345$ \\
$M_1$ [GeV] & $266.263$ \\
$M_2$ [GeV] & $30.5380$ \\
\midrule
\multicolumn{2}{l}{\emph{Derived low-energy quantities}}\\
$m_H$ [GeV] & $546.7$ \\
$m_3$ [GeV] & $537.9$ \\
$\sin\alpha$ & $-0.1670$ \\
$v_\chi$ [GeV] & $13.44$ \\
$\lambda_1$ & $0.04974$ \\
$\lambda_5$ & $-0.3636$ \\
$\mu_2^2$ [GeV$^2$] & $-6.859\times10^{3}$ \\
$\mu_3^2$ [GeV$^2$] & $2.461\times10^{5}$ \\
$(\kappa_f^h,\kappa_V^h,\kappa_\gamma^h)$ & $(0.99792,1.01624,0.99503)$ \\
$(\Gamma_{H_3^+},\Gamma_{H_5^+},\Gamma_{H_5^{++}})$ [GeV] & $(1.027,0.8885,0.9080)$ \\
${\cal B}(H_5^+\to W^+Z)$ & $1.0000$ \\
${\cal B}(H_5^{++}\to W^+W^+)$ & $1.0000$ \\
HiggsBounds maximum rate ratio & $0.7886$ \\
HiggsSignals $p_{\rm HS}$ & $0.6447$ \\
VBF charged-$H_5$ rate ratio & $0.631$ \\
DY charged-$H_5$ rate ratio & $0.312$ \\
\bottomrule
\end{tabular}

%% file: story_matter_inputs.tex
\begin{tabular}{ll}
\toprule
Input & Common value\\
\midrule
$(M_{N_1},M_{N_2},M_{N_3})$ [TeV] & $(3,4,5)$\\
$V_R^\ell$ & $U_{\rm PMNS}^*$\\
$(m_{\Delta_R^{++}},m_{\Delta_L^{++}},m_{\Delta_L^+})$ [TeV] & $(20,20,20)$\\
$M_D$ [GeV], $v_L$ [GeV] & $10^{-3}\mathbf1_3,\quad10^{-4}$\\
Light spectrum & Normal ordering, $m_{\nu_1}=0.010$ eV\\
$(\sin^2\theta_{12},\sin^2\theta_{13},\sin^2\theta_{23})$ & $(0.307,0.02224,0.454)$\\
$(\delta_{\rm CP},\alpha_{21},\alpha_{31})$ & $(177^\circ,0,0)$\\
$(\Delta m_{21}^2,\Delta m_{31}^2)$ [eV$^2$] & $(7.49\times10^{-5},2.513\times10^{-3})$\\
\bottomrule
\end{tabular}

%% file: story_matching.tex
\begin{tabular}{lr}
\toprule
Quantity & Value\\
\midrule
\multicolumn{2}{l}{\emph{EFT evolution at $M_R$}}\\
Largest absolute dimensionless scalar coupling & $0.9843$ \\
\midrule
\multicolumn{2}{l}{\emph{Triplet mass-splitting match}}\\
$\delta_1(M_R)$ [GeV$^2$] & $2.241\times10^{3}$ \\
$\Delta_{\rm EFT}=-2\delta_1$ [GeV$^2$] & $-4.482\times10^{3}$ \\
$\kappa_{R2}^{\rm match}(M_R)$ & $-9.54953\times10^{-4}$ \\
\midrule
\multicolumn{2}{l}{\emph{Evolved cubic and quartic EFT coefficients}}\\
$\delta_2$ [GeV] & $-1.815$ \\
$\delta_3$ & $0.001104$ \\
$\delta_4$ & $-0.02649$ \\
$\delta_5$ & $0.02638$ \\
$\delta_6$ & $0.01101$ \\
$\delta_7$ & $-0.007350$ \\
\bottomrule
\end{tabular}